\documentclass[aps,prapplied,twocolumn,groupedaddress,reprint]{revtex4-2}
\usepackage{amsmath}
\usepackage{graphicx}
\usepackage{xcolor}
\usepackage{booktabs}
\usepackage{hyperref}
\usepackage[caption=false]{subfig}

\graphicspath{{figures/}}

\newcommand{\keff}{k^{2}_{\mathrm{eff}}}

\begin{document}
\title{Decoupling transduction efficiency and substrate loss in
thin-film AlN surface-acoustic-wave resonators on epitaxy-constrained
substrates}
\author{D.\ Henn}
\email[]{henn@physik.unik-frankfurt.de}
\author{A.\ G.\ Schuck}
\author{S.\ K{\"o}lsch}
\author{M.\ Huth}
\affiliation{Physikalisches Institut, Goethe-Universität Frankfurt, 60438 Frankfurt am Main, Germany}
\date{September 27, 2026}

\begin{abstract}
Piezoelectric thin films enable acoustic-wave transduction on material
platforms that are inaccessible to conventional surface-acoustic-wave (SAW)
devices based on bulk piezoelectric crystals. They can generate
surface-confined elastic fields that couple to excitations in functional thin
films grown on non-piezoelectric, epitaxy-compatible substrates. They can also route
acoustic waves into membranes made from established microelectromechanical
materials such as silicon nitride or silicon. Yet the conditions under which
such transducers produce clean and useful resonances remain poorly understood.

Here we disentangle the mechanisms controlling one-port resonators formed from
c-axis AlN on insulating sapphire and on conductive or high-resistivity
silicon which we benchmark against bulk LiNbO\textsubscript{3}. We find that resonance
depth and line shape correlate with distinct design parameters. The attainable
transduction is set by the electromechanical coupling, which scales with the
film-thickness-to-wavelength ratio $h/\lambda$. The observed systematic change
from Lorentzian spectra on high-resistivity Si to Fano-like spectra on p-Si is
consistent with a conductivity-dependent nonresonant electrical path. Within
the present sample set, a clean, visible resonance occurs only when sufficiently
strong transduction and a resistive substrate are combined.
Sample-specific lossless modal calculations give substrate-guided Rayleigh
couplings of $0.05$--$0.23\,\%$ for the investigated Si geometries, while the
generic direct-AlN/Si branch approaches a ceiling of approximately $0.44\,\%$.
From our estimates we conclude that neither acoustic leakage nor reflector transmission
or intrinsic material damping are the origin of the conductivity-correlated line
shape. From these results we infer design rules for integrating acoustic
transduction with epitaxy-constrained materials. We also analyze the prospects for
free-standing AlN/Si\textsubscript{3}N\textsubscript{4} membranes supporting
Lamb modes as a route beyond the bulk-substrate coupling ceiling while
removing the underlying Si conduction path from the active area.
\end{abstract}
\maketitle
\section{Introduction}
\label{sec:Introduction}

Surface acoustic waves (SAWs) provide a uniquely controllable dynamic strain
field: a monochromatic, GHz-range, surface-confined elastic wave whose
amplitude, frequency and propagation direction are set lithographically by an
interdigital transducer (IDT). This makes SAW devices a versatile platform for
coupling elastic strain to the functional properties of a material placed in the
wave's path. A prominent example is the magnetoacoustic coupling between SAW
phonons and magnons via acoustically driven ferromagnetic resonance and
spin-wave excitation in magnetostrictive films~\cite{weiler2011,dreher2012}.
More recently, dynamic strain has been used to probe and drive elastocaloric
effects in shape-memory-alloy (SMA) thin films~\cite{bechtold2012}, and the
coupling of strain to the magnetic order is of current interest in newly
identified magnetic phases such as altermagnets~\cite{smejkal2022}. The same
transduction underlies a broad class of resonant sensors, in which the frequency
of a SAW resonator responds to surface mass loading, strain or
pressure~\cite{delsing2019}.

Realizing such experiments imposes a constraint.
Conventional SAW devices are built on bulk piezoelectric substrates, such as
LiNbO\textsubscript{3}, quartz or LiTaO\textsubscript{3}, on which IDTs launch a
SAW directly and efficiently. When the functional target
layer must be grown epitaxially, however, the substrate is no longer free
to choose: its material, crystallographic orientation and surface chemistry are
dictated by the epitaxy of that layer (lattice match, desired texture etc.).
Substrates suited to this purpose, like MgO, SrTiO\textsubscript{3}, sapphire,
GaAs or silicon, among others, are in general not piezoelectric. Conversely, the
target film can rarely be grown on LiNbO\textsubscript{3} or quartz in the
required quality and orientation. One therefore cannot assume that growth on a
piezoelectric substrate is possible.

A natural resolution is to separate the two requirements. A thin-film
piezoelectric is deposited on the substrate suited to the target-layer epitaxy.
The SAW is excited by IDTs on this film and propagates through the (patterned)
target layer, and is read out either as the transmission $S_{21}$ of a delay
line or the reflection $S_{11}$ of a one-port resonator, to provide two examples. 
In many cases, aluminium nitride is a suitable choice of piezoelectric thin 
film material: it is deposited by reactive sputtering at relatively low substrate
temperatures, develops a c-axis (0001) texture on a wide
range of substrates without poling, and is chemically robust~\cite{dubois1999}.
In this scheme the piezoelectric layer supplies only the transduction, decoupled
from the substrate and orientation required to grow the functional material in the
desired epitaxial orientation.

However, these advantages are offset by challenges. Thin-film piezoelectric
transduction on a foreign, non-ideal substrate has two weaknesses.
These are readily conflated and hard to disentangle from
S-parameters alone. First, the electromechanical coupling of a thin film can be
very small: for a substrate-guided mode most of the acoustic energy resides in
the non-piezoelectric substrate. As a consequence, the effective coupling $\keff$ depends
strongly on the ratio of film thickness to acoustic wavelength, $h/\lambda$, and
is intrinsically limited at the wavelengths set by realistic IDT pitches.
Second, the substrate itself can degrade the device: a strong mismatch between
the substrate bulk-wave velocities and the film SAW velocity can render the surface
mode leaky. The energy then radiates into the bulk rather being transported by the SAW.
Aside from that, a conductive or semiconducting substrate introduces parasitic dielectric
and ohmic losses that compete with the piezoelectric excitation for the
input power. In practice, these mechanisms show up as weak, distorted resonances
like asymmetric Fano-like line shapes. Because their microscopic origin is ambiguous,
finding a solution remains difficult.

Here we examine these effects systematically, using AlN as the thin-film
piezoelectric on three classes of substrate chosen to span the relevant regimes:
a bulk LiNbO\textsubscript{3} as representative of the ideal case; insulating
sapphire; and silicon in two forms, namely conductive p-type and insulating
float-zone. Calibrated one-port resonator $S_{11}$ measurements on a set of
samples varying substrate, AlN thickness and IDT geometry are analyzed within a
numerical framework: a multilayer piezoelectric dispersion solver that
yields $\keff$, a fully anisotropic Stroh/Christoffel kernel with a leaky-pole
search that resolves guided versus radiating modes and crystallographic
anisotropy, and a resonator circuit model that links the modal quantities to the
measured line shape.

The analysis separates two contributions to the observable response. The
calculated transduction is governed by $\keff(h/\lambda)$, whereas the measured
Fano-versus-Lorentzian trend correlates with substrate conductivity and can be
reproduced by adding a nonresonant parallel path to the resonator circuit. Within
the present sample set we obtain a clean, visible resonance only when a
sufficiently large $h/\lambda$ and a high-resistivity substrate are combined.
Even at optimal $h/\lambda$ the substrate-guided Rayleigh coupling of AlN saturates roughly an
order of magnitude below LiNbO\textsubscript{3}. From our analysis we derive transferable design rules for thin-film-piezoelectric SAW transduction on constrained substrates. Finally,
we outline, on a simulation basis, how a transition to plate (Lamb) modes in a
free-standing membrane raises the coupling beyond the bulk limits. Going such a
route will neither be always necessary nor always available, but is directly
relevant to applications such as SAW pressure sensing.

\section{Experimental}
\label{sec:Experimental}

\subsection{Thin-Film Preparation and Characterization}
\label{subsec:ThinFilmPreparationAndCharacterization}

\begin{figure*}[htp]
\centering
\includegraphics[width=0.96\textwidth]{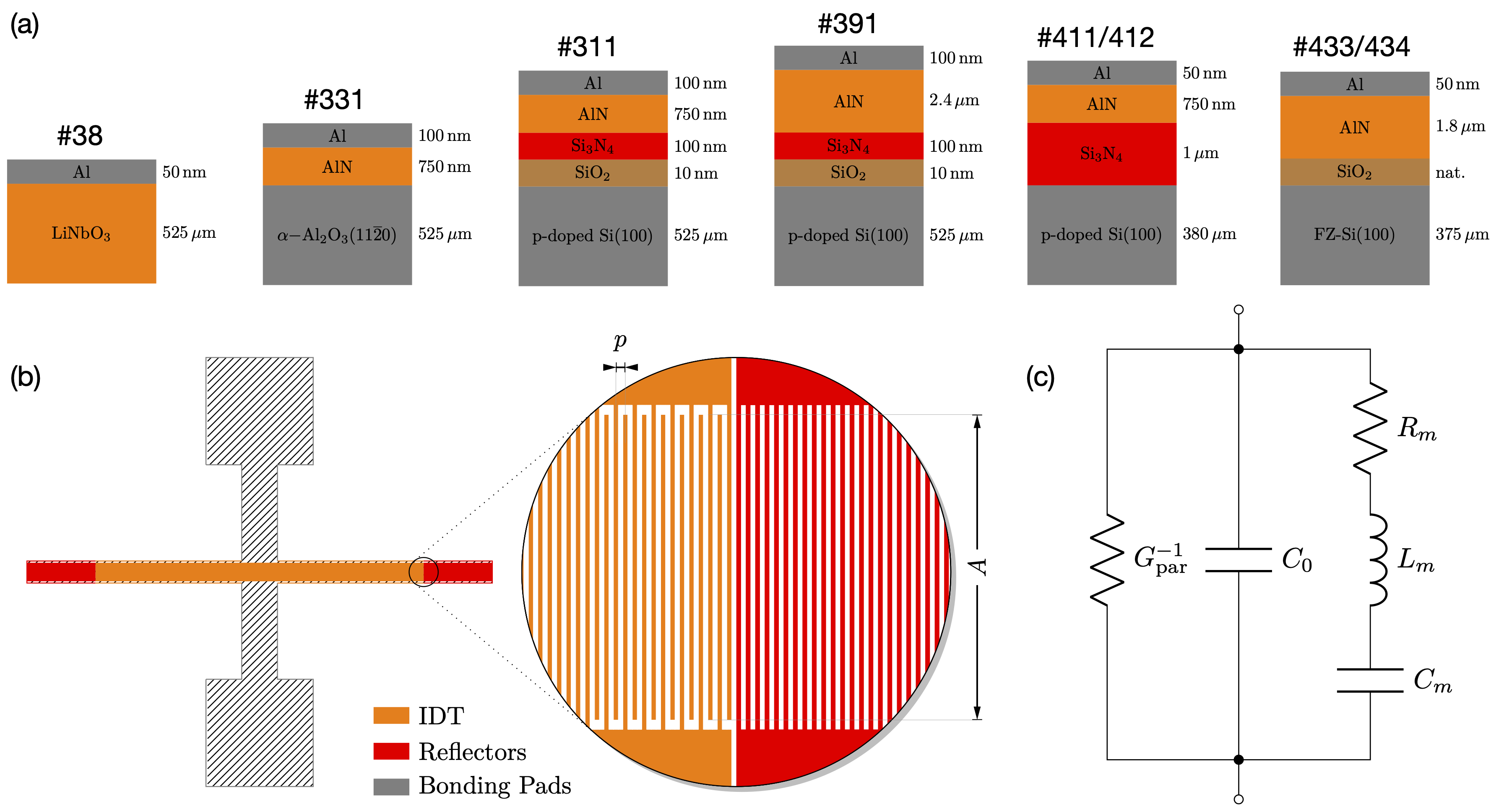}
\caption{(a) Overview of substrates and layer stacks with sample numbers used in this work. (b) Schematic of the one-port resonator with Al-IDT, Al reflectors, a detailed view of the IDT-to-reflector interface and pitch $p$. $A$ indicates the aperture size. (c) Equivalent circuit model of the one-port resonator with additional parasitic conductance. See text for details.}
\label{fig:stacks_opr_bvd}
\end{figure*}

The sample set comprises a bulk LiNbO\textsubscript{3} reference substrate
($0.525\,\mathrm{mm}$ thick) without an AlN overlayer and reactively sputtered
AlN films with a (0001) out-of-plane texture on non-piezoelectric sapphire and
silicon substrates (see Figure \ref{fig:stacks_opr_bvd}(a)). The bulk $(11\bar{2}0)$ sapphire substrates are
$0.525\,\mathrm{mm}$ thick. Silicon was used in two forms: weakly p-doped
Si(100) with an electrical resistivity of $1$--$20\,\Omega\,\mathrm{cm}$ and
high-resistivity float-zone Si(100) with
$\rho_{\mathrm{el}}\gtrsim10^4\,\Omega\,\mathrm{cm}$; both types are
$0.375\,\mathrm{mm}$ thick and differ in their bulk properties primarily in
electrical conductivity. The realized silicon device stacks additionally
differ in their electrical isolation: the p-Si samples include a deposited
Si\textsubscript{3}N\textsubscript{4} layer to suppress quasi-dc leakage paths
between the conductive substrate and the IDT and reflector electrodes, whereas
the FZ-Si samples have no deposited Si\textsubscript{3}N\textsubscript{4} and
retain only the native SiO\textsubscript{2} surface layer. The AlN thickness is
varied between $750\,\mathrm{nm}$ and $2.4\,\mu\mathrm{m}$.

\subsubsection{Thin-Film Preparation}

The films were deposited by radio-frequency (RF) sputtering in a vacuum
chamber with a base pressure below $10^{-7}\,\mathrm{mbar}$. Samples were
introduced through a separate load-lock chamber. An Al target of
$99.999\,\%$ purity (Evochem GmbH), $50\,\mathrm{mm}$ in diameter and
$5\,\mathrm{mm}$ thick, served as the material source. The target-to-substrate
distance was approximately $33\,\mathrm{mm}$. The
$10\times10\,\mathrm{mm}^2$ substrates were screw-clamped to a metallic holder
mounted on a rotary feedthrough and radiatively heated from the rear. Because
the temperature was monitored indirectly with a thermocouple, the stated
substrate temperatures are approximate. The substrates were held at ground
potential during deposition.

For AlN deposition, the substrates were heated to approximately
$360^{\circ}\mathrm{C}$. The Ar and N\textsubscript{2} flows were controlled
independently, with an Ar:N\textsubscript{2} flow ratio of $3{:}1$ and a total
process pressure of $6\times10^{-3}\,\mathrm{mbar}$. An RF power of
$100\,\mathrm{W}$ was applied, and an automatic matching network minimized the
power reflected toward the RF generator. An independent calibration under
identical conditions yielded an AlN deposition rate of approximately
$6.25\,\mathrm{nm/min}$. The Al electrodes were deposited at room temperature
using an RF power of $50\,\mathrm{W}$ in pure Ar at
$5.8\times10^{-3}\,\mathrm{mbar}$. Separate calibration depositions yielded an
Al growth rate of approximately $10\,\mathrm{nm/min}$.

\subsubsection{Characterization}

X-ray diffraction (XRD) measurements were performed using a Bruker D8
Discover high-resolution diffractometer equipped with a Cu anode and a
G\"obel mirror in parallel-beam geometry. No diffracted-beam monochromator
was used. Symmetric $2\theta$--$\omega$ scans were recorded over
$25^\circ \leq 2\theta \leq 85^\circ$ with a step size of $0.01^\circ$.
Apart from the substrate reflections, only the AlN(0002) and AlN(0004)
reflections were detected [Fig.~\ref{fig:s11regimes}(a)]. No additional
AlN reflections with intensities exceeding approximately $1\,\%$ of the
AlN(0002) peak intensity were observed, demonstrating a pronounced (0001)
out-of-plane texture.

Because the diffracted beam was not monochromatized, additional
Cu-$K_\beta$ and W-$L_\alpha$ contributions occur at the corresponding
lower diffraction angles, most prominently for the intense substrate
reflections. In particular, the peak at $2\theta=32.2^\circ$ is assigned
to the Cu-$K_\beta$ contribution of the AlN(0002) reflection and does not
indicate a secondary AlN orientation. The mosaic spread was quantified by
the full width at half maximum (FWHM) of $\omega$ rocking curves through
the AlN(0002) reflection. For the samples represented in the XRD overview,
the FWHM ranged from approximately $1.6^\circ$ to $3.9^\circ$. A
representative rocking curve is shown in the inset of
Fig.~\ref{fig:s11regimes}(a).

\subsection{Device Fabrication and Measurement}
\label{subsec:DeviceFabricationAndMeasurement}

All resonators use a single one-port geometry, as is schematically shown in Figure \ref{fig:stacks_opr_bvd}(b). Table~\ref{tab:idt} lists the structural parameters. The interdigital transducer (IDT) has a finger width of either $w=3\,\mu\mathrm{m}$ or $5\,\mu\mathrm{m}$, a metallization ratio of $50\,\%$, and a pitch of $p=6\,\mu\mathrm{m}$ or $10\,\mu\mathrm{m}$. The corresponding acoustic wavelengths are $\lambda=2p=12\,\mu\mathrm{m}$ and $20\,\mu\mathrm{m}$, respectively. The aperture is fixed at $A=200\,\mu\mathrm{m}$, and the number of IDT fingers is $N=383$ or $N=150$. Two synchronous, ungrounded reflector gratings, each containing $M=160$ or $M=320$ fingers, close the cavity.

The devices were fabricated by direct-write optical lithography using a
maskless UV-A system ($\mu$MLA, Heidelberg Instruments). The electrodes on the
LiNbO\textsubscript{3} samples were patterned by lift-off. The negative-tone
photoresist AR-N 4340 (Allresist GmbH) was spin-coated to a thickness of
$1.4\,\mu\mathrm{m}$ and prebaked on a hot plate at
$90^{\circ}\mathrm{C}$ for $60\,\mathrm{s}$. After exposure with a dose of
$140\,\mathrm{mJ/cm^2}$, a post-exposure bake was performed at
$95^{\circ}\mathrm{C}$ for $120\,\mathrm{s}$. The resist was then developed
for $60\,\mathrm{s}$ in undiluted AR 300-475. Following sputter deposition of
$50$--$100\,\mathrm{nm}$ of Al, lift-off was performed by ultrasonication in
acetone.

Because AlN is attacked by conventional alkaline developers, the electrodes
on the AlN-coated, non-piezoelectric substrates were defined by subtractive
patterning. A blanket Al film was deposited before applying the positive-tone
photoresist AZ 701 (MicroChemicals), which was spin-coated to a thickness of
$1\,\mu\mathrm{m}$ and baked at $90^{\circ}\mathrm{C}$ for $60\,\mathrm{s}$.
The resist was exposed with a dose of $220\,\mathrm{mJ/cm^2}$, baked at
$110^{\circ}\mathrm{C}$ for $60\,\mathrm{s}$, and developed for
$60\,\mathrm{s}$ in undiluted, metal-ion-free AZ 326 developer. The electrode
pattern was transferred into the Al film by low-energy Ar-ion etching at an
ion energy of approximately $500\,\mathrm{eV}$. A custom-built broad-beam
anode-layer ion source (ALIS) was used, yielding an effective Al etch rate of
approximately $1\,\mathrm{nm/min}$.

The complex reflection coefficient $S_{11}$ was measured using a compact
libreVNA vector network analyzer (revision B\_6L, firmware v1.6.0) controlled
with software version v1.6.4. The data were exported in Touchstone format for
further analysis. The samples were connected to the VNA through SMA coaxial
cables and a printed-circuit-board adapter; electrical contact between the
sample and adapter was established using $25\,\mu\mathrm{m}$-diameter Au wire
bonds. A short--open--load--through (SOLT) calibration was performed at the SMA
cable reference planes over the range from $1\,\mathrm{MHz}$ to
$1\,\mathrm{GHz}$ using 4501 frequency points. For measurements over narrower
frequency spans, the calibration coefficients were interpolated automatically
by the control software. The intermediate-frequency bandwidth was
$1\,\mathrm{kHz}$, and the source power was $-10\,\mathrm{dBm}$ for all
measurements.

\begin{table}[ht]
\centering
\caption{Structural parameters of the one-port resonator.}
\label{tab:idt}
\begin{tabular}{lp{0.63\columnwidth}}
\toprule
Parameter & Value\\
\midrule
Finger width $w$ & $3\,\mu$m ($5\,\mu$m variant)\\
Metallisation ratio & $50\,\%$\\
Pitch $p$ & {$6\,\mu$m or $10\,\mu$m $\newline\Longrightarrow \lambda=2p=12\,\mu$m or $20\,\mu$m} \\
Aperture $A$ & $200\,\mu$m\\
IDT fingers $N$ & 383 or 150\\
Reflector fingers $M$ & 160 or 320 (synchronous, ungrounded)\\
\bottomrule
\end{tabular}
\end{table}

\section{Modeling Framework}
\label{sec:NumericalModel}

Our numerical analysis addresses three different questions. (i) What are the mode-specific disperson relations and electromechanical coupling efficiencies for
the different experimental stacks? (ii) Under which conditions is the
substrate-guided wave bound to the surface or radiates into the bulk? (iii) How can we understand the measured complex reflection coefficient?

To answer these questions, a piezoelectric multilayer solver determines the dispersion and electromechanical coupling. A fully anisotropic elastic half-space solver is used to study the degree of substrate-guided wave leakage, and a one-port circuit model maps the modal quantities onto the complex measured reflection coefficient. Keeping these tasks separate is essential because the layered-mode calculation contains neither the finite IDT nor the electrical measurement chain: the ratio $h/\lambda$ of AlN thickness $h\equiv h_{\mathrm{AlN}}$ to acoustic wavelength $\lambda$ and the material stack determine the modal coupling, whereas the IDT finger number $N$, its capacitance, the external port coupling, and nonresonant electrical paths determine how that mode appears in $S_{11}$.

We consider a layer stack infinitely extended in the $(x,y)$-plane.
For fixed angular frequency $\omega=2\pi f$ and in-plane wave number
$k_x=2\pi/\lambda$, where $f$ is the frequency, the fields
in every homogeneous layer are expanded in partial waves. All layers share
$\omega$ and $k_x$, whereas their out-of-plane wave numbers are set by their
individual material tensors. Continuity of displacement and traction, as well as
electric potential and normal electric displacement where applicable, couples
the partial waves at the interfaces. A mechanically free surface and a decay
or radiation condition in the substrate complete the mode problem. The
modal condition is expressed as the singularity of the resulting homogeneous
global matrix. This construction follows standard partial-wave treatments of
layered elastic and piezoelectric media~\cite{auld1973,stroh1962}. Numerical
details are given in Appendix~\ref{app:numerical-method}.

\subsection{Piezoelectric Layered-Mode Model}
\label{subsec:piezo-model}

The coupled calculation is two-dimensional in the sagittal $(x,z)$ plane. In
our solver $z$ points upward, the free surface is at $z=0$, the finite layers
and substrate occupy $z<0$. All fields have the time dependence
$e^{-i\omega t}$. Along the symmetry directions considered
here, the sagittal piezoelectric problem and the horizontally polarized shear
problem form independent polarization sectors. We therefore solve only the
sagittal sector addressed by the two-dimensional IDT model. The state at a layer
boundary can therefore be written as
\begin{equation}
\boldsymbol{\xi}=
[u_x,u_z,\varphi,\sigma_{xz},\sigma_{zz},D_z]^{\mathsf T},
\label{eq:state-piezo}
\end{equation}
where $u_x$ and $u_z$ are the mechanical-displacement components,
$\sigma_{xz}$ and $\sigma_{zz}$ are stress components, $D_z$ is the normal
component of the electric-displacement field, $\varphi$ is the electric
potential, and $\mathbf{E}=-\nabla\varphi$ is the electric field. The
superscript $\mathsf T$ denotes transposition.
The c-axis AlN layer retains its complete 6mm tensor within this sagittal
subspace and obeys the stress--charge constitutive equations
\begin{equation}
\sigma_I=c^E_{IJ}S_J-e_{kI}E_k,
\quad
D_i=e_{iJ}S_J+\varepsilon^S_{ij}E_j.
\label{eq:piezo}
\end{equation}
In Eq.~\eqref{eq:piezo}, $\sigma_I$ and $S_J$ denote stress and strain in
Voigt notation, respectively, with the small-strain tensor defined by
$S_{ij}=(\partial_i u_j+\partial_j u_i)/2$. $c^E_{IJ}$ is the elastic-stiffness tensor at constant electric field, $e_{kI}$ is the piezoelectric stress tensor, $D_i$ is the electric-displacement field, and $\varepsilon^S_{ij}$ is the dielectric permittivity tensor at constant strain.
Upper-case Voigt indices $I,J=1,\ldots,6$
represent pairs of Cartesian indices, lower-case indices $i,j,k\in\{x,y,z\}$
denote Cartesian components, and repeated indices are summed. The superscripts
$E$ and $S$ specify the quantity held fixed.
The non-piezoelectric layers are represented by setting $e_{iJ}=0$. The
systematic calculations of mode frequency and $\keff$ as functions of
$h_{\mathrm{AlN}}/\lambda$ presented below are initially performed with
isotropic effective elastic constants. For the substrate, these are obtained
from Voigt--Reuss--Hill averages~\cite{hill1952}. This isotropic baseline
isolates the thickness-to-wavelength dependence from crystallographic
directionality. For Si propagation along a symmetry direction, the rotated
sagittal constants are additionally used to quantify the anisotropy correction
to the mode frequency and coupling. The full fourth-rank elastic tensor is then
introduced separately in Sec.~\ref{subsec:anisotropic-model} through the purely
elastic anisotropic kernel to assess direction-dependent velocities and
substrate leakage.

Electrical conductivity enters the quasistatic condition
$\nabla\!\cdot\!\mathbf{D}=0$ through
\begin{equation}
\varepsilon_{\mathrm{eff}}(\omega)
=\varepsilon_r\varepsilon_0+i\frac{\sigma_{\mathrm{dc}}}{\omega}.
\label{eq:epseff}
\end{equation}
Here $\varepsilon_r$ is the relative permittivity, $\varepsilon_0$ the vacuum
permittivity, and $\sigma_{\mathrm{dc}}$ the dc electrical conductivity; thus
$\varepsilon_{\mathrm{eff}}$ is the absolute complex permittivity.
With the $e^{-i\omega t}$ convention,
$\operatorname{Im}\varepsilon_{\mathrm{eff}}>0$ represents loss and a passive
complex-frequency pole lies in the lower half-plane. More explicitly, when
dissipation or radiation into the substrate prevents a strictly bound normal
mode, the eigenvalue problem is continued to a complex angular frequency
$\widetilde{\omega}=\omega_r+i\omega_i$. Its real part $\omega_r$ gives the
resonance frequency, whereas $\omega_i<0$ produces the temporal decay
$e^{\omega_i t}$. The associated loss-limited quality factor is
$Q=\omega_r/(-2\omega_i)$. The term ``pole'' refers to the corresponding
singularity of the response, locally proportional to
$1/(\omega-\widetilde{\omega})$. This complex eigenfrequency is distinct from
the complex-valued $S_{11}$ evaluated at real measurement frequencies below.

The open-surface boundary condition is stated here exactly as implemented. The vacuum occupies
$z>0$, so its decaying potential is
$\varphi_{\mathrm{vac}}=\varphi_0e^{-\kappa z}$, where $\varphi_0$ is the
surface-potential amplitude and
$\kappa=\sqrt{k_x^2}$ is the vacuum decay constant, with
$\operatorname{Re}\kappa>0$. Hence
$D_{z,\mathrm{vac}}=\varepsilon_0\kappa\varphi_0$, and continuity without free
surface charge gives
\begin{equation}
D_z-\varepsilon_0\kappa\varphi=0
\quad\text{(open)},
\qquad
\varphi=0
\quad\text{(shorted)}.
\label{eq:electrical-bc}
\end{equation}
The difference between the phase velocities $v_{\mathrm{open}}$ and
$v_{\mathrm{short}}$ obtained with these two electrical surface conditions
defines the effective electromechanical coupling factor
\begin{equation}
\keff=\frac{2(v_{\mathrm{open}}-v_{\mathrm{short}})}
{v_{\mathrm{open}}}.
\label{eq:keff}
\end{equation}


\subsection{From modal properties to the complex one-port response}
\label{subsec:bvd-model}

The multilayer calculation yields the mode frequency and $\keff$, but not the
admittance of a finite IDT. In particular, $N$ does not enter the definition of
$\keff$ in Eq.~\eqref{eq:keff}. It does affect the static capacitance and
acoustic radiation conductance, and thus the impedance presented by the finite
IDT to the $Z_0=50\,\Omega$ VNA reference port. We represent these device-level
quantities with a modified Butterworth--Van-Dyke (BVD)
circuit~\cite{vandyke1928,dahmani2020}, as shown in Figure \ref{fig:stacks_opr_bvd}(c). Using the independent engineering phasor convention $e^{+i\omega t}$, the device admittance and reflection coefficient
are
\begin{align}
Y_{\mathrm{dev}}(\omega)&=i\omega C_0+G_{\mathrm{par}}
+\frac{1}{R_m+i\omega L_m+1/(i\omega C_m)},
\label{eq:bvd-admittance}\\
S_{11}^{\mathrm{dev}}(\omega)&=
\frac{1-Z_0Y_{\mathrm{dev}}(\omega)}
{1+Z_0Y_{\mathrm{dev}}(\omega)},
\qquad Z_0=50\,\Omega.
\label{eq:bvd-s11}
\end{align}
Here $Y_{\mathrm{dev}}$ is the device admittance, $S_{11}^{\mathrm{dev}}$ its
complex voltage-reflection coefficient, and $Z_0$ the reference impedance.
$C_0$ is the static IDT capacitance, while the series branch represents the
acoustic mode through its motional resistance $R_m$, inductance $L_m$, and
capacitance $C_m$. For a specified series angular frequency $\omega_s$,
coupling, and unloaded motional quality factor $Q_m$, the
parameters are chosen as
\begin{equation}
C_m=\frac{\keff}{1-\keff}C_0,
\quad L_m=\frac{1}{\omega_s^2C_m},
\quad R_m=\frac{\omega_sL_m}{Q_m}.
\label{eq:bvd-parameters}
\end{equation}
The additional parallel conductance $G_{\mathrm{par}}$ is the lowest-order
representation of a nonresonant loss path, including a possible Joule-loss path
through a conductive substrate. Together with $C_0$, it forms a background
channel whose coherent superposition with the motional current can produce a
shallow, asymmetric response. Over a sufficiently narrow resonance window,
$G_{\mathrm{par}}$ is taken as frequency independent. A frequency-dependent
background is introduced only if it is required by the off-resonant data.

The comparison with experiment is performed on the complex quantity, not
on $|S_{11}|$ alone. After VNA calibration, a residual reference-plane offset is
represented by
\begin{equation}
S_{11}^{\mathrm{fit}}(\omega)=
e^{i[\phi_0-2(\omega-\omega_r)\tau]}
S_{11}^{\mathrm{dev}}(\omega),
\label{eq:complex-s11-fit}
\end{equation}
where $\tau$ is a residual electrical delay, $\phi_0$ the residual phase at
the reference angular frequency $\omega_r$, and $S_{11}^{\mathrm{fit}}$ the
quantity compared with experiment. The real and imaginary parts are fitted
simultaneously. Off-resonant data constrain $C_0$, $G_{\mathrm{par}}$, $\tau$,
and $\phi_0$, while the resonance constrains $\omega_s$, $Q_m$, and -- if it is
not fixed to the layered-mode result -- $\keff$. This separation is essential
because the depth of the $S_{11}$ minimum is determined not only by the
electromechanical coupling, but also by motional loss, nonresonant background
admittance, and impedance matching to the $50\,\Omega$ measurement port. Dip
depth alone is therefore not a quantitative measure of $\keff$. It also
provides a direct test of the substrate
loss hypothesis: the geometrically closest p-Si and FZ-Si devices can be fitted
with the same circuit topology, after which the inferred background admittance
and motional parameters can be compared. In our fits below, we report parameter
uncertainties and correlations because $C_0$, $G_{\mathrm{par}}$, $Q_m$, and
$\keff$ are not all independently identifiable from magnitude data alone. Furthermore,
a weakly dispersive background is represented to first order by
$G_{\mathrm{par}}(f)=G_0+G_1(f-f_r)$. This adds a baseline slope but no
second resonant branch.


\subsection{Anisotropic leakage analysis}
\label{subsec:anisotropic-model}

The isotropic baseline as described in subsection~\ref{subsec:piezo-model} cannot
decide whether a surface wave couples to the slow
shear branch of cubic Si. We therefore use a second, purely elastic kernel
with the full fourth-rank elastic-stiffness tensor
$C_{ijkl}$~\cite{stroh1962}. To keep its
half-space convention distinct from that above, let $d=-z$ denote depth into
the substrate ($d>0$). A partial wave is written as
$u_k=a_k\exp[i(k_xx+qd-\omega t)]$, where $a_k$ is a
displacement-polarization amplitude and $q$ the wave-number component along
$d$. Its admissible values follow from the Christoffel
equation~\cite{auld1973}
\begin{equation}
C_{ijkl}k_jk_l a_k=\rho\omega^2a_i,
\quad \mathbf{k}=(k_x,0,q),
\label{eq:christoffel}
\end{equation}
where $\rho$ is the mass density and $\mathbf{k}$ is the wave vector. This is
the plane-wave form of the elastodynamic equation: the matrix
$\Gamma_{ik}=C_{ijkl}k_jk_l$ is the Christoffel matrix, and its eigenvectors
give the allowed displacement polarizations with eigenvalues $\rho\omega^2$.
For a homogeneous bulk medium these eigenvalues determine the acoustic phase velocities. Here
$k_x$ and $\omega$ are fixed, so the determinant condition is instead solved
for the admissible depth wave numbers $q$.
Crystal orientation is included by rotating the complete fourth-rank tensor.
For real $\omega$, admissible substrate waves either decay with depth
($\operatorname{Im}q>0$) or carry time-averaged energy into the substrate.
The surface-wave condition is the singularity of the traction matrix formed
from these three waves. A leaky pole has
$\omega=\omega'-i\omega''$, where $\omega'$ is its oscillation frequency and
$\omega''>0$ its temporal amplitude-decay rate, from which
\begin{equation}
Q_{\mathrm{rad}}=\frac{\omega'}{2\omega''},
\qquad \alpha\lambda\simeq\frac{\pi}{Q_{\mathrm{rad}}},
\label{eq:leaky-q}
\end{equation}
where $Q_{\mathrm{rad}}$ is the radiation-limited quality factor and $\alpha$
is the amplitude attenuation coefficient. The continuation of
the outgoing roots to complex frequency is described in
Appendix~\ref{app:anisotropic-selection}. Along the Si symmetry directions,
the corresponding rotated sagittal elastic constants can additionally be used
in the piezoelectric solver to evaluate their effect on $\keff$.

\subsection{Validation}

The simulation workflow was implemented in Python using NumPy and SciPy and tested
independently of the experimental spectra. The experimental data, source code,
material parameters, and input files required to reproduce all figures and
calculations reported here are openly available on Zenodo~\cite{henn2026zenodo}.
The elastic and piezoelectric solvers reproduce analytic plate and half-space
limits~\cite{auld1973}. The electrical implementation is tested by the absence
of a frequency-independent electrostatic root and by directly checking the
sign of the effective permittivity for positive conductivity. The anisotropic
tensor rotation is checked against closed-form cubic bulk velocities.
Table~\ref{tab:val} summarizes the quantitative test results.

\begin{table*}[htp]
\centering
\caption{Independent validation tests of the numerical framework.}
\label{tab:val}
\begin{tabular}{p{0.58\textwidth}p{0.16\textwidth}}
\toprule
Test and reference or physical criterion & Result\\
\midrule
Free plate dispersion versus the analytic Rayleigh--Lamb equation
& $\leq2\,$m/s ($<0.05\,\%$)\\
Isotropic half-space versus the analytic Rayleigh velocity
& $0.015\,\%$ deviation\\
No frequency-independent electrostatic root for a free dielectric plate
at 100, 300, and 900 MHz & {\ \newline satisfied}\\
Conducting dielectric with $\sigma_{\mathrm{dc}}>0$:
$\operatorname{Im}\varepsilon_{\mathrm{eff}}>0$ & satisfied\\
AlN bulk coupling $e_{33}^{2}/(c^E_{33}\varepsilon^S_{33})$
& $6.36\,\%$\\
Cubic Si bulk velocities versus closed-form symmetry-direction values
& $<0.001\,\%$ deviation\\
\bottomrule
\end{tabular}
\end{table*}

\noindent\textit{Use of artificial-intelligence tools.---}
OpenAI Codex using GPT-5.6 Sol with High reasoning effort (accessed September
2026) was used interactively to assist with the development, review, and
debugging of Python code for the layered-wave calculations, anisotropic
leakage analysis and BVD fitting. It was used in particular to examine
mathematical notation, sign conventions, numerical
procedures, and the interpretation of calculated and fitted results. The
authors specified the physical models, boundary conditions, material
parameters, sample geometries, fitting ranges, and validation criteria. All
AI-assisted code was inspected and executed by the authors. The reported
results were verified against analytic limiting cases, regression tests,
symmetry relations, and the underlying raw measurement data. The authors
independently assessed all scientific interpretations and retain full
responsibility for the results.

\section{Results and Discussion}
\label{sec:ResultsAndDiscussion}

\subsection{Experimental Results}
\label{subsec:ExperimentalResults}

We now turn to the experimental results for the set of substrate materials.
Table~\ref{tab:matrix} summarizes the main observations. 

\begin{table*}[htp]
\centering
\caption{Sample matrix and measured line shapes. The tabulated dip depths are descriptive and are
not used as direct measures of $\keff$.}
\label{tab:matrix}
\begin{tabular}{@{}llllll@{}}
\toprule
Sample & Substrate & AlN & Si\textsubscript{3}N\textsubscript{4} & IDT ($w$/$N$) & Line shape / depth\\
\midrule
38 & LiNbO\textsubscript{3} (ref.) & -- & -- & $3\,\mu$m/383 & Lorentzian, $\sim$35\,dB\\
331 & Al\textsubscript{2}O\textsubscript{3} & $750\,$nm & -- & $3\,\mu$m/383 & Lorentzian, $1.5$--$1.8\,$dB\\
311 & p-Si & $750\,$nm & $100\,$nm & $3\,\mu$m/383 & Fano-like, $<1\,$dB\\
411 & p-Si & $750\,$nm & $1\,\mu$m & $3\,\mu$m/383 & Fano-like, $<1\,$dB\\
412 & p-Si & $750\,$nm & $1\,\mu$m & $5\,\mu$m/383 & Fano-like, $<1\,$dB\\
491 & p-Si & $2.4\,\mu$m & $100\,$nm & $5\,\mu$m/383 & Fano-like, $<1\,$dB\\
433 & FZ-Si & $1.8\,\mu$m & -- & $5\,\mu$m/150\footnote{$M=320$} & nearly symmetric, $\sim$0.3\,dB\\
434 & FZ-Si & $1.8\,\mu$m & -- & $3\,\mu$m/383 & nearly symmetric, $\sim$3\,dB\\
\bottomrule
\end{tabular}
\end{table*}

\begin{figure*}[htp]
\centering
\subfloat[][Symmetric Bragg scan for AlN grown on different substrates as indicated.]{%
\includegraphics[width=0.48\textwidth]{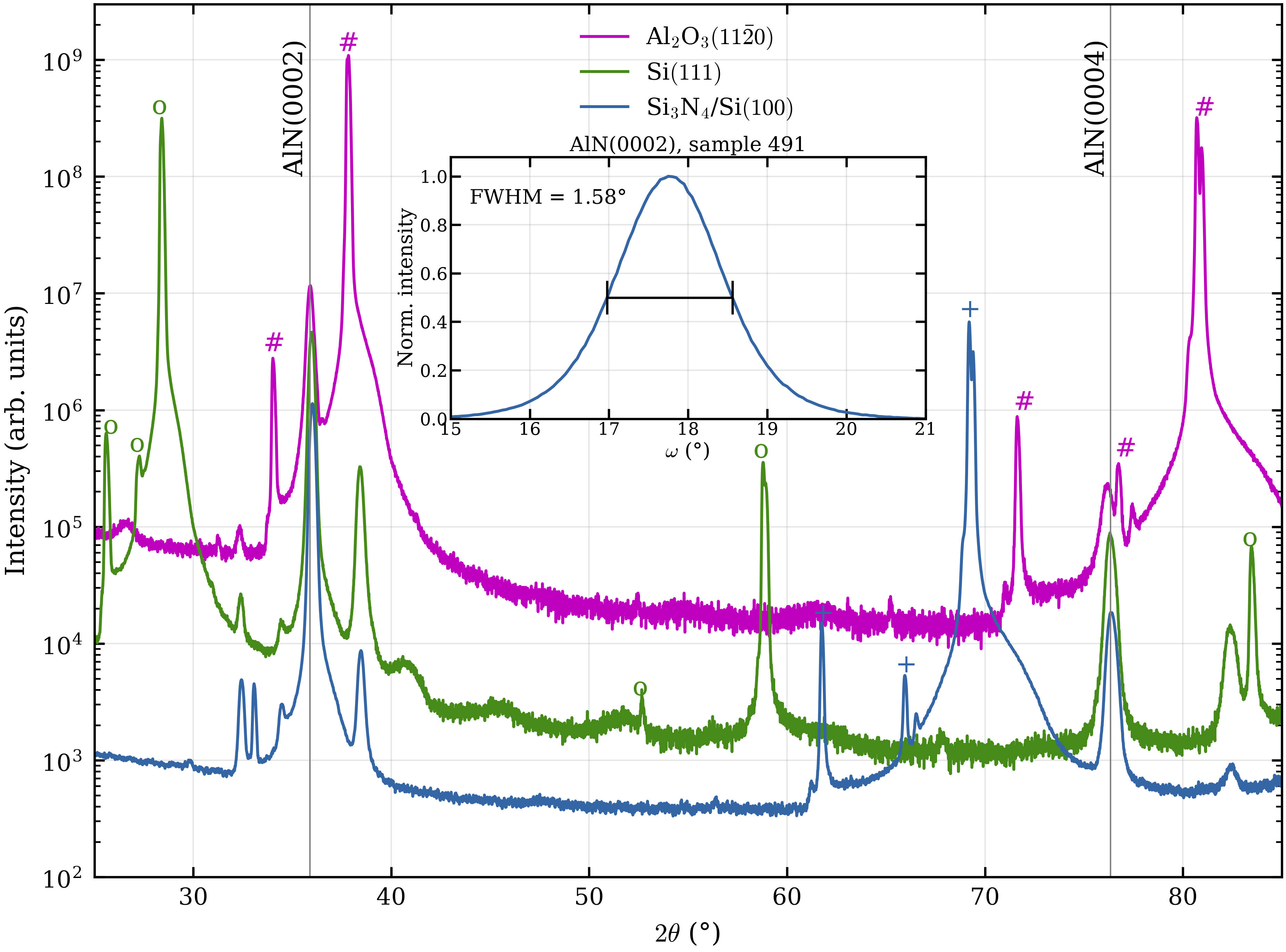}}\hfill
\subfloat[][Bulk lithium niobate, sample 38: approximately 35 dB.]{%
\includegraphics[width=0.48\textwidth]{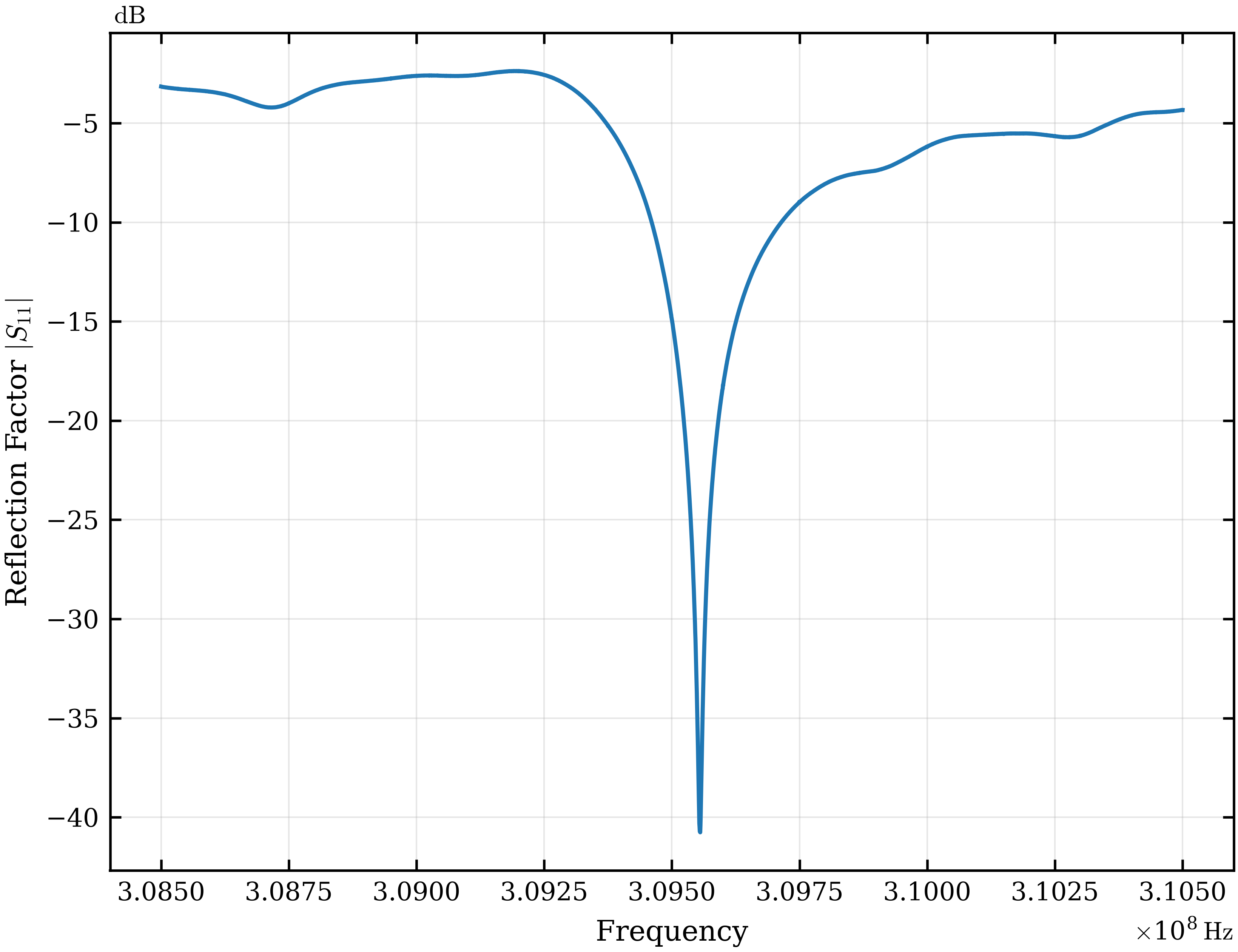}}
\par\medskip
\subfloat[][AlN/sapphire, sample 331: clean dip of approximately 1.5 dB.]{%
\includegraphics[width=0.48\textwidth]{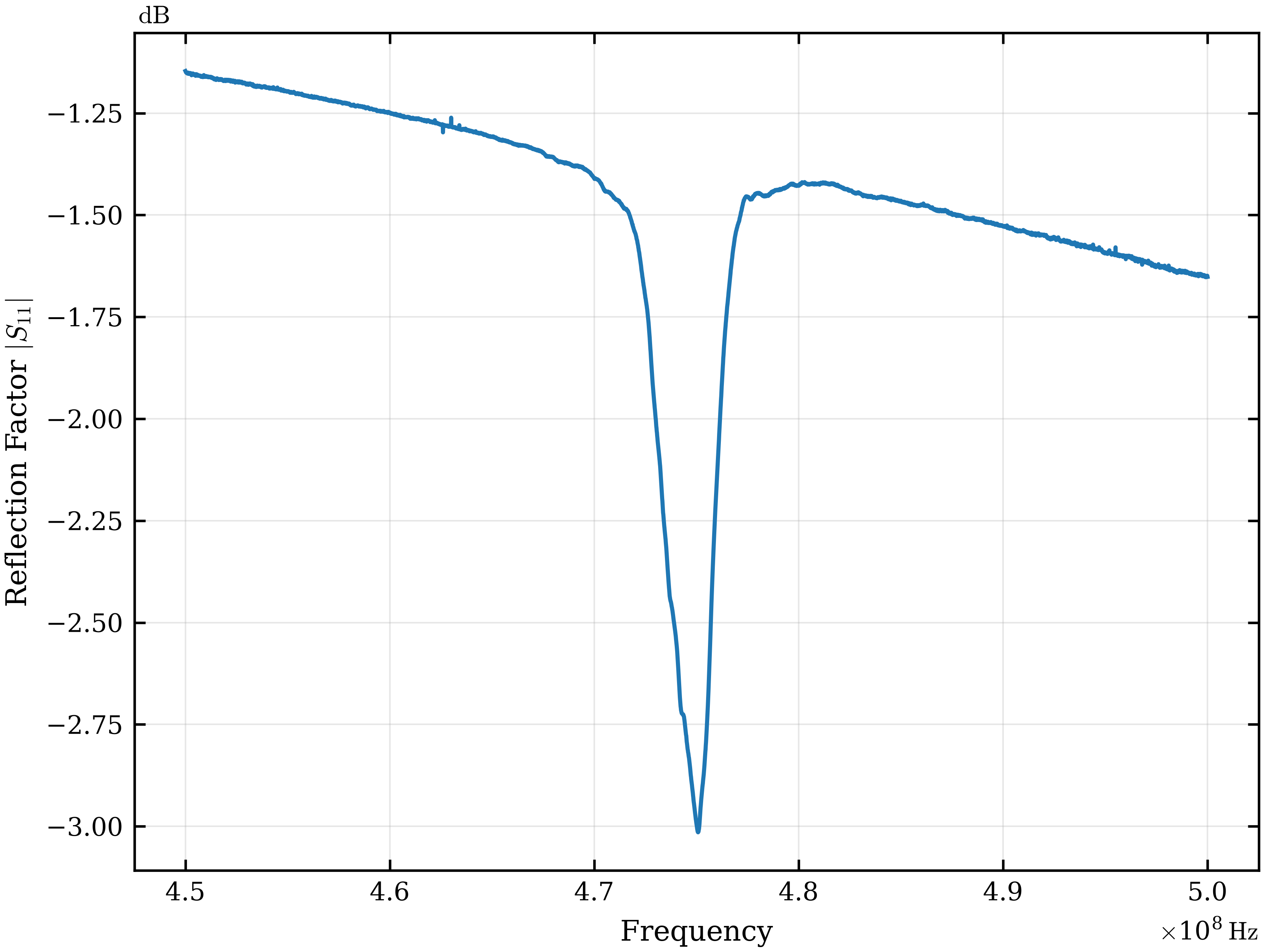}}\hfill
\subfloat[][AlN/silicon nitride/Si, sample 311: Fano-like, below 1 dB.]{%
\includegraphics[width=0.48\textwidth]{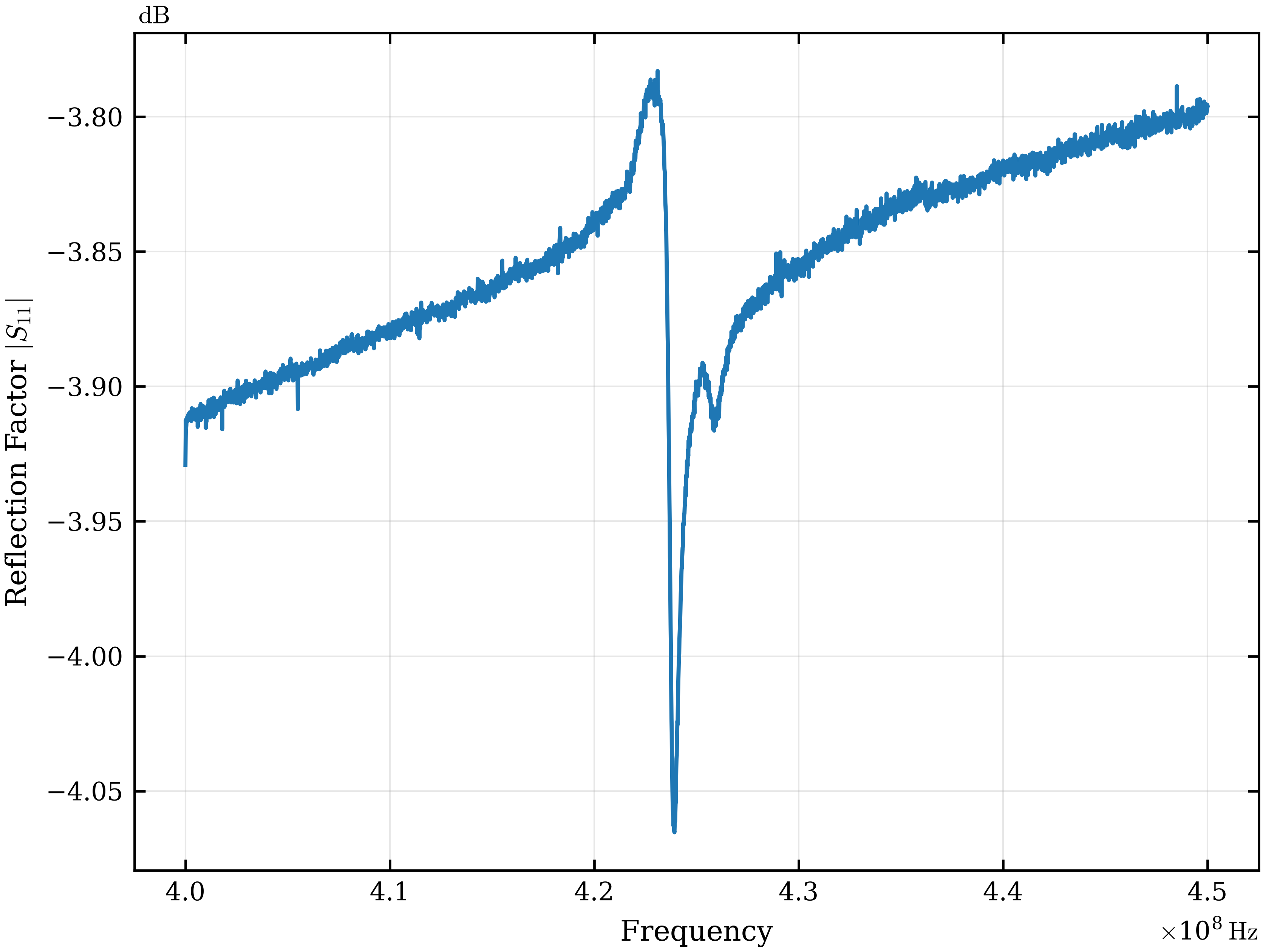}}
\caption[Structural characterization and benchmark reflection spectra.]{Structural characterization and benchmark reflection spectra.
(a) Symmetric XRD Bragg scans of the AlN thin films on different substrates as indicated to
illustrate their c-axis texture; Inset: Representative rocking curve of AlN (0002) reflexion
for thin film on p-Si with $100\,$nm Si\textsubscript{3}N\textsubscript{4}. Measured $S_{11}(f)$ for comparable IDT geometries
on (b) bulk LiNbO\textsubscript{3} (sample 38), (c) AlN/sapphire (sample 331), and (d)
AlN/Si\textsubscript{3}N\textsubscript{4}/p-Si (sample 311). The dip depths cannot be
converted into coupling coefficients without accounting for loss and the
nonresonant background.}
\label{fig:s11regimes}
\end{figure*}

In the reflection spectrum $S_{11}(f)$ on bulk LiNbO\textsubscript{3}, a clean
Rayleigh resonance is observed with a dip of about $35\,$dB
(Fig.~\ref{fig:s11regimes}b), confirming the functionality of the transducer
geometry. On $750\,$nm AlN on bulk sapphire, the resonance persists as a
nearly symmetric dip of about $1.5$ to $1.8\,$dB
(Fig.~\ref{fig:s11regimes}c). The smaller dip is consistent with the much
smaller calculated coupling of thin-film AlN, although dip depth alone also
depends on internal and external loss and on the electrical background. On the
AlN/Si\textsubscript{3}N\textsubscript{4}/p-Si stack the clean resonance
disappears. Instead a Fano-like spectral feature with side structures emerges
near $423\,$MHz for the used Al electrodes. The same qualitative line shape is
observed for all four p-Si samples in Table~\ref{tab:matrix}, despite their
different AlN and Si\textsubscript{3}N\textsubscript{4} thicknesses and IDT
pitches. For analogous samples with Cr/Au metallisation this
feature shifts to about $383\,$MHz due to the heavier mass loading. The total amplitude change is well below $1\,$dB
(Fig.~\ref{fig:s11regimes}d).

The four p-Si samples provide an internal robustness test of the line-shape
classification. They span AlN thicknesses from $750\,$nm to $2.4\,\mu$m,
Si\textsubscript{3}N\textsubscript{4} thicknesses from $100\,$nm to $1\,\mu$m,
and finger widths of $3\,\mu$m and $5\,\mu$m, corresponding to wavelengths of
$12\,\mu$m and $20\,\mu$m, respectively. All four nevertheless display
Fano-like structures. Thus substantial changes in piezoelectric thickness,
dielectric separation, and $h_{\mathrm{AlN}}/\lambda$ affect neither the
qualitative line-shape class nor its association with p-Si within the present
matrix. These parameters can still modify the modal coupling, impedance match,
and dip depth.

The comparison between substrate classes is not a full comparison of all
possible combinations of the input variable, but it contains useful
geometric overlap. For example, FZ-Si sample 434 shares its
$3\,\mu$m finger width and $N=383$ with p-Si samples 311 and 411, whereas
FZ-Si sample 433 shares its $5\,\mu$m finger width with p-Si samples 412 and
491. Both FZ-Si devices show nearly symmetric resonances, while all four p-Si
devices show Fano-like responses. The device stacks necessarily differ with the
substrate class: Si\textsubscript{3}N\textsubscript{4} is required on p-Si to
suppress quasi-dc leakage to the electrodes, whereas the FZ-Si samples have no
deposited isolation layer and only a native SiO\textsubscript{2} surface layer. The
recovery of a symmetric line shape on FZ-Si therefore cannot be attributed to a
thicker dielectric spacer. Across the full matrix, substrate resistivity and
the associated isolation scheme correlate most consistently with the
Fano-versus-symmetric distinction, although the available samples do not
isolate substrate conductivity as the only changed parameter in a matched pair.

The FZ-Si comparison exemplifies that despite being within the same line-shape
class the visibility varies. Sample 433 already displays a nearly symmetric
feature with $N=150$, but its depth is only about $0.3\,$dB. Sample 434,
with $N=383$ and $\lambda=12\,\mu$m, reaches about $3\,$dB near $419\,$MHz.
The deeper response is consistent with stronger transduction and a different
impedance match. Because $h_{\mathrm{AlN}}/\lambda$, $N$, and the layer stack
change between these two samples, the present data do not assign the increase
uniquely to an individual structural parameter. In particular, AlN and
Si\textsubscript{3}N\textsubscript{4} cannot generally be
combined into a single thickness parameter, since only AlN is piezoelectric, whereas
both layers affect the acoustic confinement and electrical background.

We arrive now at the central question: why does AlN on the
Si\textsubscript{3}N\textsubscript{4}/Si stack fail to produce a clean, deep
resonance, and which mechanisms are consistent with the recovery of a visible
feature when a resistive substrate and stronger transduction are combined? The
modelling below addresses these questions; the complex $S_{11}$ comparison
described in Sec.~\ref{subsec:bvd-model} provides the next quantitative test.

\subsection{Numerical Results}
\label{subsec:NumericalResults}

The resonance near $420\,$MHz is assigned to the substrate-guided Rayleigh wave
of the layered stack. We first quantify its transduction, then test an electrical
background mechanism for the line shape, and finally assess alternative acoustic
limitations.

\subsubsection{Transduction: the coupling factor $\keff(h/\lambda)$}
Table~\ref{tab:keff} gives sample-specific values of $\keff$, obtained from the
open/short velocity difference using the layer thicknesses and wavelengths of
Table~\ref{tab:matrix}. For the conducting p-Si samples, the substrate
conductivity is set to zero only in this modal calculation. The resulting
quantity is a structural transduction reference for the corresponding layer
stack. We do this because allowing the half-space itself to screen the field would
change the electrical boundary conditions on more than the IDT surface, so the open/short
difference would no longer have its usual interpretation as a device coupling
coefficient. The measured effect of conductivity is instead introduced through
the nonresonant admittance in the response model below.

\begin{table}[ht]
\centering
\caption{Sample-specific $\keff$ from the lossless open/short comparison
(isotropic substrate constants). For p-Si, $\sigma_{\mathrm{dc}}=0$ is imposed
only to define the structural reference described in the text. The native
oxide on FZ-Si is omitted because its nanometer-scale thickness is acoustically
negligible at the wavelengths considered here.}
\label{tab:keff}
\begin{tabular}{llccc}
\toprule
Sample & Stack & $h_{\mathrm{AlN}}/\lambda$ & $\keff$ & $f\,$[MHz]\\
\midrule
331 & AlN/sapphire & 0.0625 & $0.088\,\%$ & 490.2\\
311 & AlN/$0.10\,\mu\mathrm{m}$ Si\textsubscript{3}N\textsubscript{4}/p-Si & 0.0625 & $0.106\,\%$ & 413.3\\
411 & AlN/$1.0\,\mu\mathrm{m}$ Si\textsubscript{3}N\textsubscript{4}/p-Si & 0.0625 & $0.104\,\%$ & 411.9\\
412 & AlN/$1.0\,\mu\mathrm{m}$ Si\textsubscript{3}N\textsubscript{4}/p-Si & 0.0375 & $0.050\,\%$ & 247.9\\
491 & AlN/$0.10\,\mu\mathrm{m}$ Si\textsubscript{3}N\textsubscript{4}/p-Si & 0.1200 & $0.191\,\%$ & 246.3\\
433 & AlN/FZ-Si & 0.0900 & $0.150\,\%$ & 247.1\\
434 & AlN/FZ-Si & 0.1500 & $0.223\,\%$ & 410.3\\
\bottomrule
\end{tabular}
\end{table}

\begin{figure*}[htp]
\centering
\includegraphics[width=0.85\textwidth]{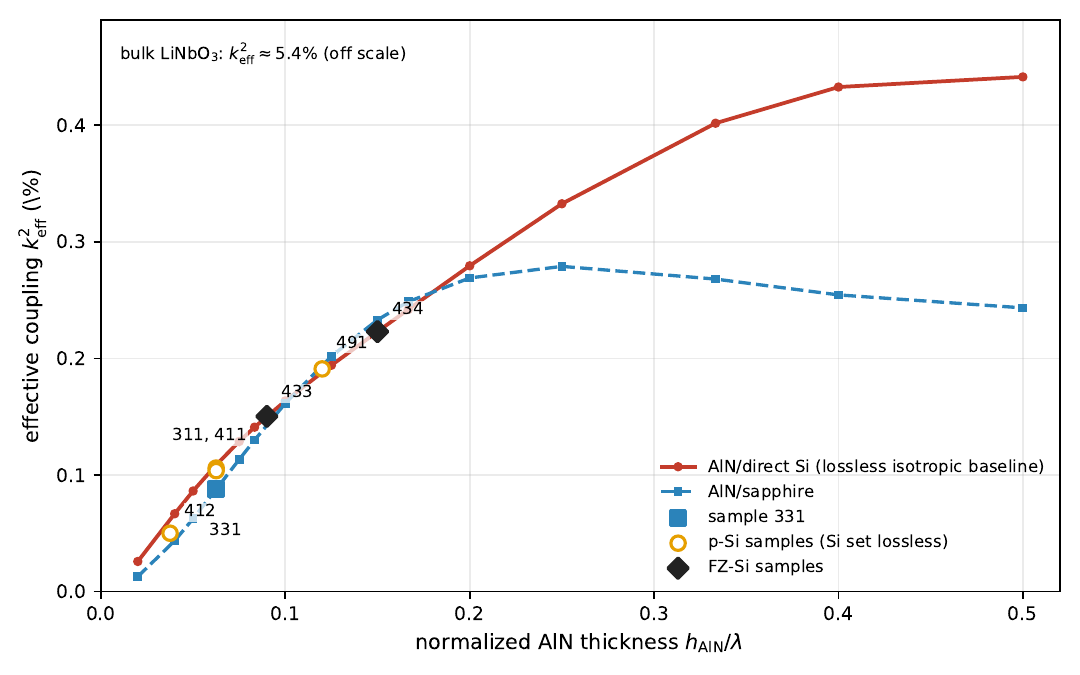}
\caption{Effective coupling $\keff$ of the substrate-dominated SAW versus
$h_{\mathrm{AlN}}/\lambda$. Lines are generic lossless isotropic baselines for
direct AlN/Si and AlN/sapphire. Symbols are from calculations for the sample stacks
and wavelengths in Table~\ref{tab:matrix}. The p-Si symbols use
$\sigma_{\mathrm{dc}}=0$ solely to define a structural open/short reference.
The FZ-Si native oxide is acoustically negligible on this scale.
LiNbO\textsubscript{3} lies off scale.}
\label{fig:keff}
\end{figure*}

The sample-specific structural values span $0.050$--$0.223\,\%$ and all lie on
the rising part of the thickness dependence (Fig.~\ref{fig:keff}). Samples 331
and 311 have the same AlN thickness and wavelength and give $0.088\,\%$ and
$0.106\,\%$, respectively; sample 411, despite its thicker nitride isolation
layer, gives a similar $0.104\,\%$. Thus the elastic stack alone does not explain
the large difference between the sapphire and p-Si spectra. Within the Si set,
the smaller $h_{\mathrm{AlN}}/\lambda$ of sample 412 gives the lowest value,
$0.050\,\%$, whereas sample 434 reaches the largest value, $0.223\,\%$.

The continuous curves in Fig.~\ref{fig:keff} are generic lossless design
baselines, not additional sample simulations. For direct AlN on Si the
substrate-guided Rayleigh branch approaches $\keff\simeq0.44\,\%$ by
$h_{\mathrm{AlN}}/\lambda\simeq0.4$--$0.5$, still more than an order of
magnitude below bulk LiNbO\textsubscript{3} ($\sim5.4\,\%$). The sapphire curve
is close to the Si baseline for thin AlN but reaches a lower maximum of about
$0.28\,\%$. Introducing the full cubic anisotropy of Si changes the coupling
modestly compared with this overall scale: along $\langle110\rangle$, for
example, $\keff$ is $0.122\,\%$ for sample 311 and $0.233\,\%$ for sample 434,
compared with the isotropic values $0.106\,\%$ and $0.223\,\%$.

\subsubsection{Line shape and substrate conductivity}
The resistivity scale supports a conductivity-dependent electrical background.
At $423\,$MHz the ratio of conduction to displacement current in Si is
\begin{equation}
\tan\delta=\frac{\sigma_{\mathrm{dc}}}{\omega\varepsilon}
=\frac{\rho_c}{\rho_{\mathrm{el}}},\quad
\rho_c=\frac{1}{\omega\varepsilon}\approx360\,\Omega\,{\rm cm}.
\label{eq:si-crossover}
\end{equation}
Here $\tan\delta$ is the conduction-to-displacement-current ratio,
$\varepsilon=\varepsilon_r\varepsilon_0$ is the absolute low-field
permittivity of Si, $\rho_{\mathrm{el}}=1/\sigma_{\mathrm{dc}}$ its electrical
resistivity, and $\rho_c$ the resistivity at which the two current densities
are equal. Thus FZ-Si with $\rho_{\mathrm{el}}\gtrsim10^4\,\Omega\,$cm is displacement-current dominated
($\tan\delta\lesssim0.04$), whereas p-Si with
$\rho_{\mathrm{el}}\approx1$--$20\,\Omega\,$cm
is conduction-current dominated ($\tan\delta\approx18$--$360$). In the modified
Butterworth--Van-Dyke model, a nonzero $G_{\mathrm{par}}$ adds a coherent,
nonresonant current to the motional response. Their interference can transform a
nearly symmetric dip into a shallow Fano-like feature, as is generally possible
for piezoelectric resonators with a parallel background path~\cite{wang2024fano}.

This mechanism is consistent with the systematic FZ-Si/p-Si contrast in
Table~\ref{tab:matrix}. The persistence of Fano-like structures across all four
p-Si devices, despite their different film thicknesses and IDT pitches, and the
nearly symmetric responses of both FZ-Si devices make substrate conductivity
the common physical parameter most closely associated with the line-shape
change. Experimentally, this conductivity contrast is inseparable from the
corresponding isolation scheme: the p-Si devices require a
Si\textsubscript{3}N\textsubscript{4} layer, whereas the FZ-Si devices carry
only native SiO\textsubscript{2}. The p-Si response remains Fano-like as the
Si\textsubscript{3}N\textsubscript{4} thickness changes from $100\,$nm to
$1\,\mu$m, which argues against a particular nitride thickness as the origin of
the asymmetry. This correlation over several samples is stronger than any individual
cross-substrate pair, because no such pair differs in substrate conductivity
alone. The magnitude data do not determine $G_{\mathrm{par}}$ uniquely, however,
because cable delay, impedance mismatch, static capacitance, and other
feedthrough paths can produce correlated changes in $|S_{11}|$.

\begin{figure*}[htp]
\centering
\includegraphics[width=0.82\textwidth]{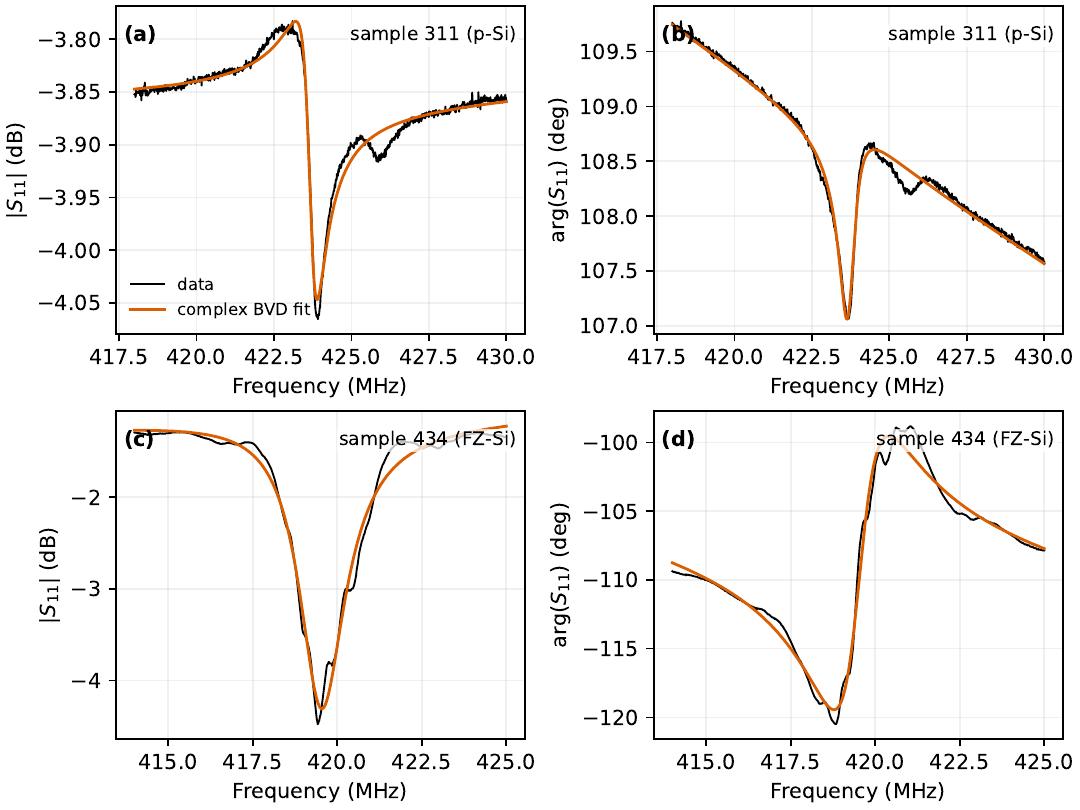}
\caption{Complex BVD fits of p-Si sample 311 [(a), (b)] and
FZ-Si sample 434 [(c), (d)]. The left column shows magnitude and the right
column phase; black curves are calibrated data and orange curves are the
simultaneous complex fits with an affine background conductance. The dominant
resonance is reproduced in both cases. The structured deviations, particularly
for sample 434, show that a single motional branch does not describe all nearby
features; see text for details.}
\label{fig:probe434}
\end{figure*}

We therefore fitted the calibrated complex data of p-Si sample 311 and FZ-Si
sample 434 using Eq.~\eqref{eq:complex-s11-fit}. Both quadratures
were fitted simultaneously over 418--430 MHz and 414--425 MHz, respectively.
The same single-mode circuit topology was used for both samples, including the
affine background $G_{\mathrm{par}}(f)$ defined in
Sec.~\ref{subsec:bvd-model}. The resulting effective parameters are summarized
in Table~\ref{tab:bvd-fits}, and the magnitude and phase are compared with the
fits in Fig.~\ref{fig:probe434}. These parameters characterize the complete
one-port response. We note that the fitted $\keff$ should not be interpreted
as an independently deduced thin-film material constant.

\begin{table*}[htp]
\caption{Effective parameters from simultaneous fits to the real and imaginary
parts of $S_{11}$. Here $G_0=G_{\mathrm{par}}(f_r)$, with
$f_r=424.0\,$MHz for sample 311 and $419.5\,$MHz for sample 434, and
$\eta_{\mathrm{bg}}=G_0/(2\pi f_r C_0)$ compares the conductive and capacitive
parts of the fitted background. The last digit is not intended to imply a
corresponding absolute accuracy. Systematic sensitivity to the background model
is discussed in the text.}
\label{tab:bvd-fits}
\begin{ruledtabular}
\begin{tabular}{lrrrrrr}
Sample & $f_s$ (MHz) & $Q_m$ & $k^2_{\mathrm{BVD}}$ (\%) & $C_0$ (pF) & $G_0$ (mS) & $\eta_{\mathrm{bg}}$\\
\hline
311 (p-Si)  & 423.693 & 693 & 0.0071 & 14.657 & 28.557 & 0.731\\
434 (FZ-Si) & 419.354 & 246 & 0.1457 &  6.922 &  2.487 & 0.136\\
\end{tabular}
\end{ruledtabular}
\end{table*}

Varying the fit window and replacing the affine background by a constant one
gives $f_s=423.54$--$423.69\,$MHz, $Q_m=477$--693, and
$k^2_{\mathrm{BVD}}=0.0071$--$0.0134\,\%$ for sample 311. The corresponding
ranges for sample 434 are 419.27--419.42 MHz, 205--246, and
0.1457--0.1921\,\%. These ranges quantify model and window sensitivity rather
than statistical confidence intervals.

For sample 434, the fitted $k^2_{\mathrm{BVD}}=0.146$--$0.192\,\%$ is of the
same order as, but somewhat below, the sample-specific modal value
$\keff=0.223\,\%$. For sample 311 the fitted range, $0.007$--$0.013\,\%$, is
instead far below its lossless structural reference of $0.106\,\%$. This is not
a direct discrepancy between two measurements of the same quantity: the p-Si
modal value is defined with the substrate conductivity suppressed, whereas the
BVD parameter is inferred from the complete finite-device response and is
correlated with the fitted background. The contrast nevertheless illustrates
why neither resonance depth nor a structural open/short calculation alone
quantifies the usable coupling of a conducting-substrate device.

The fitted background conductance is about 11 times larger for sample 311.
Even after normalization by the fitted static susceptance,
$\eta_{\mathrm{bg}}$ is larger by a factor of about 5.4. This result supports
the conductivity interpretation more directly than the magnitude line shape
alone, but it does not constitute an isolated substrate-resistivity comparison as
the devices have different layer stacks and IDT geometries, and
$G_{\mathrm{par}}$ also absorbs non-substrate feedthrough. Allowing the affine
background reduces the complex root-mean-square residual of sample 311 from
0.00220 to 0.00092 and changes its extracted $Q_m$ and coupling; for sample 434
the corresponding reduction is only from 0.01399 to 0.01369. Background-model
sensitivity is therefore a relevant systematic uncertainty, especially for the
shallow p-Si response.

The residual shoulders of sample 434 should not be assigned to the principal
Rayleigh pole. In a control experiment on another FZ-Si resonator
we found clear evidence for an extrinsic acoustic-feedback path. Coating
the surface regions between the outer reflector edges and the chip boundaries
with a thin photoresist layer completely suppresses the satellite minima, while
the principal minimum remains at the same frequency. This selective suppression
is consistent with added SAW attenuation in these regions and indicates that
the satellite features arise from wave components transmitted through the reflectors
and returned along substrate-wide paths by chip-edge reflections and argues against
additional guided branches of the layer stack. Indeed, the laterally homogeneous
sagittal-wave solver finds no second branch in the relevant frequency interval.

\subsubsection{Separating line shape, transduction, and impedance matching}
The sample comparisons distinguish three levels of interpretation. First, the
Fano-like response persists across the four p-Si samples as
$h_{\mathrm{AlN}}/\lambda$ and the dielectric separation are varied, whereas
both FZ-Si samples show nearly symmetric resonances. The line-shape class thus
correlates most directly with substrate resistivity and its associated
isolation scheme. Second, the modal transduction is governed primarily by
$h_{\mathrm{AlN}}/\lambda$ and the stack.
Third, the observed dip depth additionally depends on how the finite IDT and
resonator are matched to the electrical port. A high-resistivity substrate can
therefore expose a symmetric resonance without guaranteeing a deep dip, as
illustrated by sample 433.

The BVD circuit makes the distinction explicit. At series resonance the
motional conductance is
\begin{equation}
G_m(\omega_s)=\frac{1}{R_m}=\omega_s C_m Q_m
\simeq \omega_s C_0\keff Q_m
\quad (\keff\ll1).
\label{eq:motional-conductance}
\end{equation}
Thus $h_{\mathrm{AlN}}/\lambda$ enters through $\keff$, whereas $N$ and the
electrode geometry enter through $C_0$ and the external coupling. The two FZ-Si
samples show that a nearly symmetric line shape can occur for both $N=150$ and
$N=383$, but their different dip depths cannot be assigned to $N$ alone because
$h_{\mathrm{AlN}}/\lambda$ and the layer stack also differ.

For an ideal one-port resonance without a nonresonant background, temporal
coupled-mode theory gives, at the resonance angular frequency $\omega_0$,
\begin{equation}
S_{11}(\omega_0)=\frac{\kappa_i-\kappa_e}{\kappa_i+\kappa_e},
\quad
Q_L^{-1}=Q_i^{-1}+Q_e^{-1},
\label{eq:critical-coupling}
\end{equation}
where $\kappa_i$ and $\kappa_e$ are the internal and external decay rates,
$Q_i$ and $Q_e$ the corresponding quality factors, and $Q_L$ the loaded
quality factor. The deepest dip occurs at
critical coupling, $\kappa_i=\kappa_e$ (or $Q_i=Q_e$). Both strongly undercoupled
and strongly overcoupled devices can have shallow magnitude responses
~\cite{lee2019}. Consequently, a larger $\keff$ increases the available
motional conductance but does not by itself guarantee a deeper dip. The actual
coupling regime must be obtained from the complex fit, which separates the
resonant pole, background response, and residual reference-plane phase.

\subsubsection{Assessment of alternative limitations}
We next assess three acoustic mechanisms that could also weaken the response.

\begin{figure*}[htp]
\centering
\includegraphics[width=0.5\textwidth]{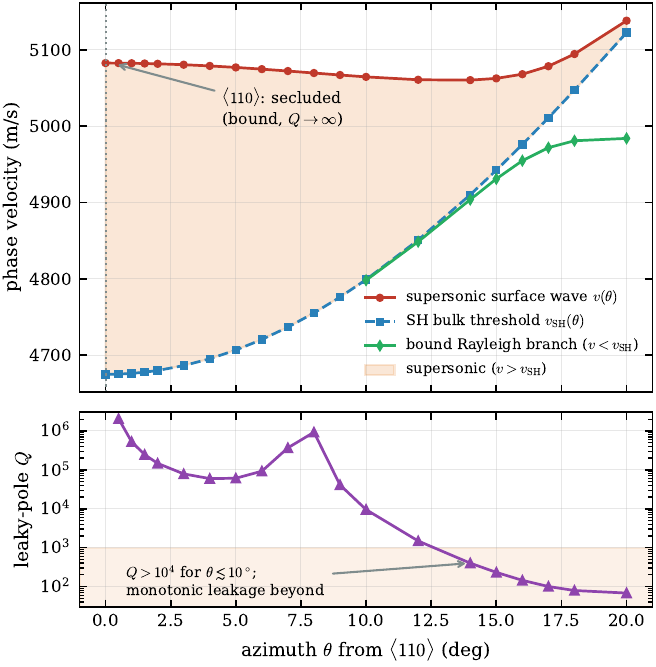}
\caption{Top: phase velocity of the supersonic surface wave of Si(001) versus
azimuth $\theta$ from $\langle110\rangle$, the slow-shear bulk threshold
$v_{\mathrm{SH}}(\theta)$, and the subsonic bound Rayleigh branch that appears
beyond $\sim16^\circ$. Bottom: leaky-pole quality factor $Q(\theta)$ of the
supersonic wave. It is bound exactly at $\langle110\rangle$, leaks only weakly
($Q\gtrsim10^{4}$) for $\theta\lesssim10^\circ$ and increasingly beyond.}
\label{fig:azimuth}
\end{figure*}

\emph{Acoustic bulk leakage.} The anisotropic kernel finds the Rayleigh mode
bound along both high-symmetry edge directions.
Along $\langle110\rangle$ the surface wave at $5083\,$m/s is supersonic with
respect to the slow shear bulk wave ($4675\,$m/s) yet bound by the mirror
symmetry of the sagittal plane (a secluded supersonic surface wave). Away from
this direction it couples to the shear bulk wave and becomes leaky; the
leaky-pole solver gives its radiation-limited quality factor
$Q(\theta)\equiv Q_{\mathrm{rad}}(\theta)$ for propagation at an azimuth $\theta$
from $\langle110\rangle$ (Fig.~\ref{fig:azimuth}). The leakage is extremely weak
at small angles, $Q$ between $5\times10^{4}$ and $2\times10^{6}$ for
$\theta\le8^\circ$, and then becomes stronger: $Q$ falls to approximately $10^{4}$ at
$10^\circ$, $1.5\times10^{3}$ at $12^\circ$, $230$ at $15^\circ$ and about
$70$ at $20^\circ$. Beyond about
$16^\circ$ a second, subsonic and therefore bound Rayleigh branch appears below
the shear threshold, which connects continuously to the ordinary Rayleigh wave
along $\langle100\rangle$ ($4918\,$m/s). Realistic misorientation ($\pm1$ to
$2^\circ$, $Q>10^{5}$) and the aperture angular spectrum
($\pm\lambda/A\approx3.4^\circ$, $Q\gtrsim6\times10^{4}$) lie in the weakly
leaky region. Orientation-induced leakage of the bare Si surface mode is
therefore unlikely to dominate near $\langle110\rangle$. This calculation does
not exclude other radiation or scattering losses of the finite, layered, and
metallized resonator.

\emph{Reflector reflectivity.} A first-order grating estimate with a per-strip
amplitude reflectivity $|r_s|\approx1$--$2.4\,\%$ gives
$|R|=\tanh(M|r_s|)\approx0.92$--$0.999$ for the $M=160$ strips used. This range
suggests substantial confinement, but it is too broad to establish that
reflector transmission is negligible. A quantitative assignment would require a
coupling-of-modes or Bloch calculation including electrode mass and stiffness,
or a device series in which $M$ is varied.

\emph{Intrinsic material damping.} Large $Qf$ products have been demonstrated
in engineered high-stress or phononically shielded AlN and
Si\textsubscript{3}N\textsubscript{4} membranes~\cite{ciers2025,tsaturyan2014}.
Those results show that these materials do not impose a universal low-$Q$
ceiling, but they are not a lower bound for the sputtered multilayer and its
electrodes at $420\,$MHz. The intrinsic $Q_i$ of the present devices must
therefore be extracted from the measured linewidth and complex response before
material damping can be ranked against reflector and scattering losses.

\subsubsection{Propagation direction}
The anisotropic kernel provides a frequency discriminator for the propagation
direction. For sample 311 the sample-specific layered model gives $416.9\,$MHz
along $\langle100\rangle$ and $424.6\,$MHz along $\langle110\rangle$, compared
with the fitted resonance frequency of $423.693\,$MHz. The corresponding values
for sample 434 are $409.8\,$MHz and $417.7\,$MHz, compared with
$419.354\,$MHz. Thus the $\langle110\rangle$ prediction differs from experiment
by only $0.22\,\%$ for sample 311 and $0.41\,\%$ for sample 434, whereas the
$\langle100\rangle$ errors are $1.61\,\%$ and $2.29\,\%$, respectively. A
representative $2\,$nm native oxide was included for sample 434; omitting it
changes the $\langle110\rangle$ frequency by less than $0.1\,$MHz. Both samples
therefore support propagation along $\langle110\rangle$. This is consistent with the
industry convention that the primary flat of (100) silicon is parallel to
$\langle110\rangle$, and was confirmed by checking the substrate edge orientation.
The present coupling calculation remains restricted to symmetry directions
along which the horizontally polarized shear component decouples. Extending the
piezoelectric kernel to arbitrary azimuths would allow transduction and leakage
to be treated self-consistently away from these directions.

\subsection{Design Rules}
\label{subsec:DesignRules}

From our analysis we now suggest a small set of transferable rules for
SAW transduction with thin piezoelectric films whenever the substrate is dictated by
something other than acoustics, for example the epitaxy of a functional layer.
They are ordered by how strongly they impact the usability of a device.

\begin{enumerate}
\item \textbf{Minimize and characterize the electrical background.} Choose an insulating
or high-resistivity substrate, $\rho_{\mathrm{el}}\gtrsim\rho_c=1/(\omega\varepsilon)$
($\approx360\,\Omega\,$cm for Si at $423\,$MHz). If a conductive substrate is
imposed by the epitaxy, consider electrostatic screening and include a complex
background in the calibration and fit. The resistivity crossover indicates
whether conduction or displacement current dominates, but it is not by itself a
sharp line-shape boundary.

\item \textbf{Use $h/\lambda$ to strengthen transduction.} The coupling grows with the
film-thickness-to-wavelength ratio, so operate as high on $\keff(h/\lambda)$ as
fabrication allows, through thick AlN and/or a fine IDT pitch. The two levers are
equivalent in the modal calculation, although changing the pitch or thickness
also changes capacitance, electrode loading, and fabrication constraints. The
finger number $N$ does not change the modal $\keff$, but it changes $C_0$ and the
external coupling and must therefore be optimized separately.

\item \textbf{Design around the calculated coupling ceiling.} For a
substrate-guided Rayleigh mode the coupling of direct AlN on Si approaches
$0.44\,\%$ (lower still, $\approx0.28\,\%$, on the stiffer sapphire), more than an
order of magnitude below LiNbO\textsubscript{3}. Design the complete electrical
and acoustic resonator around this upper limit rather than expecting
LiNbO\textsubscript{3}-like depth.

\item \textbf{Match internal and external loss.} A deep one-port dip requires
$Q_i=Q_e$, not simply the largest attainable $Q_i$. Extract both quantities from
complex $S_{11}$ and then decide whether reflector transmission, material loss,
or port coupling should be changed. The motional-conductance scale in
Eq.~\eqref{eq:motional-conductance} shows why $\keff$, $C_0$, and $Q_m$ must be
considered together.

\item \textbf{Verify the crystallographic direction.} Substrate anisotropy shifts
the SAW velocity and, for a supersonic surface wave such as that along
$\langle110\rangle$ on Si(001), permits leakage as propagation leaves the mirror
direction. For Si the wafer flat is a convenient reference. Confirm the
orientation and keep propagation within a few degrees of a bound high-symmetry
direction.

\item \textbf{To exceed the calculated bulk ceiling, change the mode family.} If the
application requires coupling beyond the bulk Rayleigh ceiling, a free-standing
membrane supporting plate (Lamb) modes relocates the strain into the film and
lifts $\keff$ several-fold (discussed below). This is a change of geometry, and is
neither always necessary nor always available.
\end{enumerate}

\noindent
The first four rules emphasize that coupling strength, electrical background,
and loss matching must be evaluated together. Rules 5 and 6 address orientation
and the choice of mode family when the substrate is fixed by the application.

\subsection{Extension to membrane-guided modes}
\label{subsec:membrane-extension}

Where an application requires coupling beyond the calculated bulk-mode
saturation, the mode family can be changed. In a free-standing membrane, AlN
and a thin Si\textsubscript{3}N\textsubscript{4} support form a plate carrying
Lamb rather than substrate-bound waves. This route is considered here on a
simulation basis; the geometry has not yet been realized experimentally.

\begin{figure*}[htp]
\centering
\includegraphics[width=0.75\textwidth]{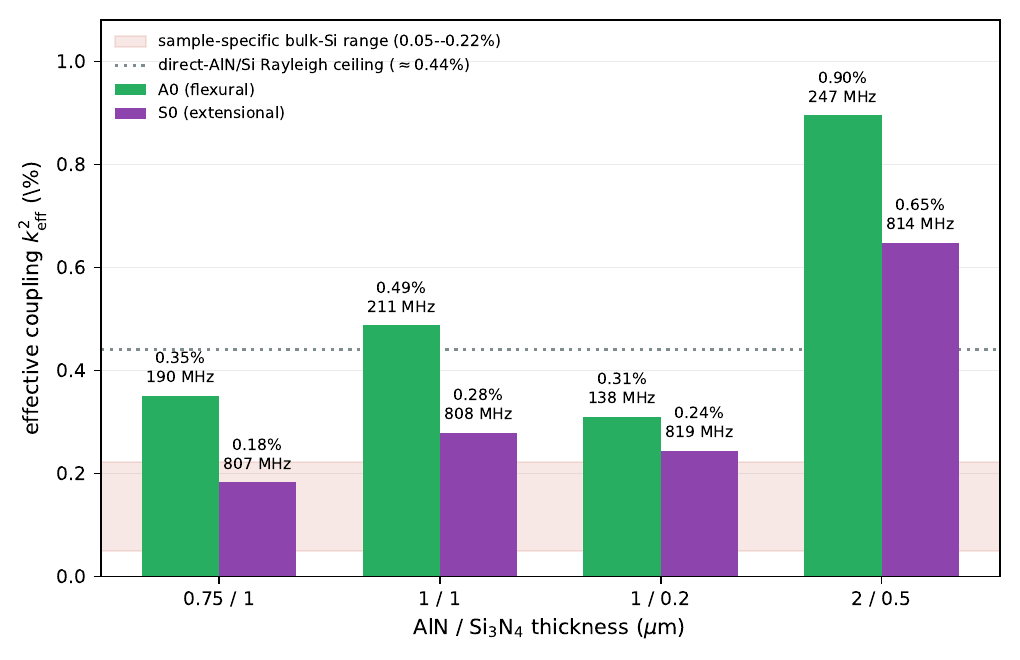}
\caption{Simulated $\keff$ of the free-standing
AlN/Si\textsubscript{3}N\textsubscript{4} membrane per Lamb branch (A0 flexural,
S0 extensional) for four geometries. The shaded band gives the range of the
sample-specific bulk-Si structural calculations in Table~\ref{tab:keff}; the
dotted line is the generic direct-AlN/Si Rayleigh ceiling. The A0 mode of the
AlN-dominated membranes rises above that ceiling.}
\label{fig:membrane}
\end{figure*}

In a plate the entire cross-section takes part in the motion, so an AlN film
that is a large fraction of the plate thickness holds a large share of the strain
energy. The flexural fundamental (A0) mode then couples more strongly than the
substrate Rayleigh mode: the model gives $\keff$ rising from about $0.35\,\%$
($0.75/1\,\mu$m AlN/Si\textsubscript{3}N\textsubscript{4}) to about $0.90\,\%$
($2/0.5\,\mu$m). Even the lower value exceeds the $0.050$--$0.223\,\%$ range
of the sample-specific bulk-Si structural calculations, while the upper value
is about twice the calculated direct-AlN/Si Rayleigh ceiling
(Fig.~\ref{fig:membrane}). Removing the silicon beneath the
active area also removes the specific substrate-conduction path represented by
$G_{\mathrm{par}}$. It should therefore reduce this contribution to the
nonresonant background, although other electrical feedthrough and anchor-mediated
acoustic paths can remain; a Lorentzian line shape is not guaranteed by release
alone.

The same membrane geometry is a promising basis for pressure sensing because
pressure-dependent stress and deflection can shift its eigenfrequency. This is
an outlook rather than a demonstrated result. Quantitative sensitivity will
depend on membrane dimensions, prestress, anchors, electrodes, and pressure
loading, none of which is included in the present infinite-plate calculation.

\section{Conclusion}
\label{sec:Conclusion}

Thin-film piezoelectric transducers can extend surface-acoustic-wave methods to
material systems whose substrates are selected for epitaxy or electronic
functionality rather than for piezoelectric performance. Our results show that
the viability of such devices cannot be assessed from resonance depth or
electromechanical coupling alone. Modal transduction, the nonresonant electrical
background, and resonator matching constitute distinct design variables that
must be controlled and interpreted separately.

This separation turns weak or asymmetric reflection spectra from an apparent
device failure into a diagnosable engineering problem. The resulting framework
provides a route toward SAW-based excitation and spectroscopy of functional thin
films on non-piezoelectric substrates, including magnetoelastic, elastocaloric,
and other strain-coupled material systems that have so far been difficult to
access with conventional SAW platforms.

Free-standing AlN/Si\textsubscript{3}N\textsubscript{4} membranes provide a
complementary extension when the coupling ceiling of substrate-guided modes
becomes limiting. Our simulations indicate that Lamb modes can increase the
coupling while removing the underlying Si conduction path from the active area;
experimental validation of this geometry remains future work.

\appendix
\section{Details of the Numerical Framework}
\label{app:numerical-method}

\subsection{Partial-wave construction and mode search}

For the piezoelectric multilayer solver, the coordinate and time conventions
are those stated in Sec.~\ref{subsec:piezo-model}: $z$ points upward and the
fields vary as $\exp[i(k_xx+qz-\omega t)]$. In an isotropic elastic layer the
longitudinal and sagittal shear vertical wave numbers obey
\begin{equation}
\begin{gathered}
q_{\mathrm P}^2=\frac{\omega^2}{v_L^2}-k_x^2,\quad
q_{\mathrm{SV}}^2=\frac{\omega^2}{v_T^2}-k_x^2,\\%
v_L=\sqrt{\frac{\lambda_L+2\mu}{\rho}},\quad
v_T=\sqrt{\frac{\mu}{\rho}}.
\end{gathered}
\label{eq:app-isotropic-q}
\end{equation}
Here $q_{\mathrm P}$ and $q_{\mathrm{SV}}$ are the vertical wave numbers of
the longitudinal (P) and sagittal shear (SV) partial waves, $v_L$ and $v_T$
their bulk velocities, $\lambda_L$ and $\mu$ the first and second Lam\'e
constants, and $\rho$ the mass density. The subscript on $\lambda_L$
distinguishes the Lam\'e constant from the acoustic wavelength $\lambda$.
For a piezoelectric or dielectric layer, insertion of the same plane-wave
ansatz into Eq.~\eqref{eq:piezo}, the equations of motion, and
$\nabla\!\cdot\!\mathbf D=0$ gives
\begin{equation}
\left(q^2\mathbf A_2+q\mathbf A_1+\mathbf A_0\right)\mathbf v=0,
\quad \mathbf v=(u_x,u_z,\varphi)^{\mathsf T}.
\label{eq:app-piezo-evp}
\end{equation}
The $3\times3$ coefficient matrices $\mathbf A_2$, $\mathbf A_1$, and
$\mathbf A_0$ collect the material tensors and the powers of $q$ after the
plane-wave substitution; $\mathbf v$ is the corresponding displacement--potential
polarization vector.
This quadratic $3\times3$ eigenvalue problem is linearized to a
$6\times6$ problem and yields six $q$ roots. In a non-piezoelectric
dielectric, they separate into four elastic P/SV roots and two quasistatic
electrical roots.

For $n_{\ell}$ finite layers, the six amplitudes per layer are collected in a
global homogeneous system
\begin{equation}
\mathbf M(\omega,k_x)\mathbf a=0.
\label{eq:app-global}
\end{equation}
Here $\mathbf a$ collects all partial-wave amplitudes and $\mathbf M$ is the
global boundary-condition matrix. Its rows enforce the surface conditions,
continuity of all six components
of Eq.~\eqref{eq:state-piezo} at every ideal interface, and the lower
half-space condition. Because the lower half-space occupies $z<0$, only
partial waves that decay or propagate toward $z\rightarrow-\infty$ are
retained. The amplitude of every evanescent partial wave in a finite layer
is referenced at the boundary toward which it decays. This column scaling
prevents exponentially growing factors from entering $\mathbf M$ and serves
the same numerical purpose as stable stiffness-matrix formulations for
layered media~\cite{wangrokhlin2001}.

At real frequency, candidate modes are first identified as minima of the
dimensionless singular residual
\begin{equation}
\eta(\omega,k_x)=
\frac{s_{\min}[\widetilde{\mathbf M}(\omega,k_x)]}
{s_{\max}[\widetilde{\mathbf M}(\omega,k_x)]},
\label{eq:app-svd}
\end{equation}
where $s_{\min}$ and $s_{\max}$ are the smallest and largest singular values,
respectively, and $\widetilde{\mathbf M}$ is obtained by normalizing each
matrix row. Thus $\eta$ is a dimensionless measure of proximity to a modal
singularity.
Local minima are refined and solutions associated with coalescing bulk roots
are rejected. The open and shorted branches are paired by frequency before
Eq.~\eqref{eq:keff} is evaluated.

\subsection{Electrical sign convention and complex poles}
\label{app:electrical-sign}

For the time factor $e^{-i\omega t}$, charge conservation in a homogeneous
conducting dielectric gives
\begin{equation}
\nabla\!\cdot(\sigma_{\mathrm{dc}}\mathbf E)
+\frac{\partial}{\partial t}
\nabla\!\cdot(\varepsilon_r\varepsilon_0\mathbf E)=0,
\end{equation}
which is equivalent to
$\nabla\!\cdot(\varepsilon_{\mathrm{eff}}\mathbf E)=0$ with
Eq.~\eqref{eq:epseff}. Thus a positive conductivity produces a positive
imaginary part of $\varepsilon_{\mathrm{eff}}$. With the same convention,
a passive mode has $\operatorname{Im}\omega<0$.

The sign in the open boundary condition follows directly from the solver
geometry. Above the surface,
\begin{equation}
\varphi_{\mathrm{vac}}(z)=\varphi_0e^{-\kappa z},\quad
E_{z,\mathrm{vac}}=-\partial_z\varphi_{\mathrm{vac}}
=\kappa\varphi_{\mathrm{vac}},
\end{equation}
and therefore $D_{z,\mathrm{vac}}=\varepsilon_0\kappa\varphi_0$ at
$z=0$. Since $D_z$ denotes the Cartesian component along the upward
$z$ axis rather than a component along an outward normal, continuity gives
the minus sign in Eq.~\eqref{eq:electrical-bc}.

Complex poles of the coupled multilayer are sought from
$\det[\mathbf S\mathbf M(\omega,k_x)]=0$, where the real diagonal row
scaling $\mathbf S$ is evaluated once at the initial frequency and then held
fixed. A frequency-dependent norm would involve complex conjugation and
would destroy the holomorphic dependence required by the Newton iteration.
For a pole $\omega=\omega'-i\omega''$, $\omega''>0$, the temporal quality
factor is $Q=\omega'/(2\omega'')$.

\subsection{Outgoing-wave selection in the anisotropic half-space}
\label{app:anisotropic-selection}

The anisotropic kernel uses the depth coordinate $d=-z$, increasing into the
substrate. Defining
\begin{equation}
\mathbf Q_{ik}=C_{i1k1},\quad
\mathbf R_{ik}=C_{i1k3},\quad
\mathbf T_{ik}=C_{i3k3},
\end{equation}
introduces the three $3\times3$ coefficient matrices $\mathbf Q$, $\mathbf R$,
and $\mathbf T$. Equation~\eqref{eq:christoffel} then becomes
the quadratic eigenvalue problem
\begin{equation}
\left[q^2\mathbf T+qk_x(\mathbf R+\mathbf R^{\mathsf T})
+(k_x^2\mathbf Q-\rho\omega^2\mathbf I)\right]\mathbf a=0,
\label{eq:app-aniso-evp}
\end{equation}
where $\mathbf I$ is the $3\times3$ identity matrix and $\mathbf a$ the elastic
polarization vector.
The associated traction is
\begin{equation}
\mathbf t=i(k_x\mathbf R^{\mathsf T}+q\mathbf T)\mathbf a.
\label{eq:app-traction}
\end{equation}
Here $\mathbf t$ is the traction-amplitude vector. The stiffness tensor is
rotated into the laboratory frame by the orthogonal rotation matrix
$\mathcal R$ according to
$C'_{ijkl}=\mathcal R_{ip}\mathcal R_{jq}\mathcal R_{kr}
\mathcal R_{ls}C_{pqrs}$ before these matrices are constructed.

At real frequency, an evanescent root is admissible when
$\operatorname{Im}q>0$. For a propagating root, the sign of
$\operatorname{Re}q$ is not sufficient in a general anisotropic material;
the code instead requires positive energy flux into the substrate,
\begin{equation}
P_d=-\frac{\omega}{2}\operatorname{Im}
\left(\sum_i t_i^*u_i\right)>0.
\label{eq:app-power-flux}
\end{equation}
Here $P_d$ is the time-averaged energy-flux density in the positive $d$
direction, $u_i$ and $t_i$ are the displacement and traction amplitudes, and
the asterisk denotes complex conjugation.
These three admissible roots form the surface traction matrix. For a complex
leaky-wave pole, the selection made on the real-frequency axis is continued
by matching the $q$ roots along a path into
$\operatorname{Im}\omega<0$. The outgoing propagating root then acquires
$\operatorname{Im}q<0$ and grows with depth. This behavior is the analytic
continuation of an outgoing leaky wave; reselecting only roots with
$\operatorname{Im}q>0$ at complex frequency would instead choose the
incoming branch.

\subsection{Material inputs and scope}
\label{app:model-inputs}

The AlN tensor used in the calculations is listed in
Table~\ref{tab:aln-inputs}. The values are those tabulated for c-axis AlN
thin films by Wang \emph{et al.}~\cite{wang2022}, based on the data of
Tsubouchi and Mikoshiba~\cite{tsubouchi1985}. The isotropic baseline inputs
for the non-piezoelectric layers are listed in Table~\ref{tab:dielectric-inputs}.
The Si elastic constants originate from the cubic data of Wortman and
Evans~\cite{wortman1965}; the Si\textsubscript{3}N\textsubscript{4} Young
modulus is based on the measurements of Chuang \emph{et al.}~\cite{chuang2004}.
The SiO\textsubscript{2} and sapphire entries follow the compilation of
Auld~\cite{auld1973}. Relative permittivities are the values implemented in
the solver.

\begin{table}[ht]
\centering
\caption{Material coefficients used for c-axis AlN. Elastic coefficients
are specified at constant electric field and given in GPa, piezoelectric stress
coefficients are in C/m$^2$, and density is in kg/m$^3$.}
\label{tab:aln-inputs}
\begin{tabular}{cccccc}
\toprule
$\rho$ & $c^E_{11}$ & $c^E_{12}$ & $c^E_{13}$ & $c^E_{33}$ & $c^E_{44}$\\
\midrule
3260 & 345 & 125 & 120 & 395 & 118\\
\bottomrule
\end{tabular}

\medskip
\begin{tabular}{ccccc}
\toprule
$e_{15}$ & $e_{31}$ & $e_{33}$ &
$\varepsilon^S_{11}/\varepsilon_0$ &
$\varepsilon^S_{33}/\varepsilon_0$\\
\midrule
$-0.48$ & $-0.58$ & 1.55 & 8.2 & 10.8\\
\bottomrule
\end{tabular}
\end{table}

\begin{table}[ht]
\centering
\caption{Isotropic effective inputs for the non-piezoelectric materials.
Lam\'e constants are in GPa and density is in kg/m$^3$. Conductivity is
varied separately for Si.}
\label{tab:dielectric-inputs}
\begin{tabular}{lrrrr}
\toprule
Material & $\rho$ & $\lambda_L$ & $\mu$ & $\varepsilon_r$\\
\midrule
Si & 2329 & 52.42 & 68.12 & 11.7\\
Si\textsubscript{3}N\textsubscript{4} & 3000 & 90.21 & 105.89 & 7.0\\
SiO\textsubscript{2} & 2200 & 16.10 & 31.20 & 3.9\\
Sapphire & 3986 & 140.8 & 164.8 & 10.0\\
\bottomrule
\end{tabular}
\end{table}

The model assumes laterally homogeneous, perfectly bonded layers and a
quasistatic electric field. The periodic IDT is represented through its
selected $k_x$, static capacitance, and electrical boundary condition rather
than as an explicit finite or Bloch structure. Consequently, $N$ affects the
one-port response through the measured or independently calculated $C_0$ and
external coupling, but it does not enter the modal $\keff$. Electrode mass and
stiffness are not part of the open--short coupling calculation. The anisotropic kernel is
elastic and is used to test substrate radiation; it is not a general
three-dimensional anisotropic piezoelectric multilayer solver. In the
comparisons reported here, substrate-conduction effects on the measured line
shape are represented by $G_{\mathrm{par}}$. The fitted $Q_m$ is therefore a
device-level motional quality factor and is not identified with a conductivity-
limited complex pole of the laterally homogeneous multilayer.

\begin{acknowledgments}
This work was financially supported by the German Research Foundation (DFG) through the Collaborative Research Center SFB TRR288
``Elasto-Q-Mat'' (Project No.~422213477, Project A4) and Lifecare ASA, Norway.
OpenAI Codex using GPT-5.6 Sol with High reasoning effort
(accessed September 2026) additionally assisted with manuscript organization,
the revision of explanatory passages, and checks of terminology,
notation, and internal consistency. The authors critically reviewed and
revised all AI-assisted text, verified the cited literature against the
original sources, and approved the final manuscript.
\end{acknowledgments}

\section*{Data Availability Statement}
The data and Python scripts that support the findings of this article and
reproduce all figures are openly available on Zenodo~\cite{henn2026zenodo}.

\bibliography{refs}

\end{document}